\documentclass[aps,prl,reprint,nofootinbib,floatfix]{revtex4-2}
\usepackage[T1]{fontenc}
\usepackage{lmodern,amsmath,amssymb,amsthm,mathtools,graphicx,microtype,xcolor}
\usepackage[hidelinks]{hyperref}
\newcommand{\Z}{\mathrm Z}
\newcommand{\X}{\mathrm X}
\newcommand{\CP}{\mathcal{CP}}
\newcommand{\HG}{\operatorname{Hyp}}
\newcommand{\U}{\mathcal U}
\newtheorem{proposition}{Proposition}
\graphicspath{{figures/}}
\hypersetup{pdftitle={Tight Analytical Bounds for Decoy-State Quantum Key Distribution},pdfauthor={Vaisakh Mannalath, Victor Zapatero, Xoel Sixto, Marcos Curty}}
\begin{document}
\title{Tight Analytical Bounds for Decoy-State Quantum Key Distribution}
\author{Vaisakh Mannalath$^{\dagger}$}
\author{V\'ictor Zapatero$^{\ddagger}$}
\author{Xoel Sixto}
\author{Marcos Curty}
\affiliation{Vigo Quantum Communication Center, University of Vigo, Vigo E-36310, Spain}
\affiliation{Escuela de Ingenier\'ia de Telecomunicaci\'on, Department of Signal Theory and Communications, University of Vigo, Vigo E-36310, Spain}
\affiliation{AtlanTTic Research Center, University of Vigo, Vigo E-36310, Spain}

\begin{abstract}
In standard analyses, the secret key rate of decoy-state BB84 quantum key distribution is limited by how tightly one can upper bound the phase-error rate of the single-photon signals.
    Such a bound depends on single-photon counts that are only known to lie within decoy-state confidence intervals.
    Here, we prove that one end of each confidence interval is enough, delivering a bound that is optimal up to a single phase error.
    In addition, by exploiting previously unused constraints, we obtain tight analytical bounds for these interval ends.
    For typical satellite links, our analysis reduces the minimum block size for positive key generation by more than half and increases the key rate more than $2.5$-fold at a representative block size, compared with the standard analysis at the same security level.
\end{abstract}
\maketitle
{\renewcommand{\thefootnote}{$\dagger$}\footnotetext{Contact author: vmannalath@vqcc.uvigo.es}}
{\renewcommand{\thefootnote}{$\ddagger$}\footnotetext{Contact author: vzapatero@vqcc.uvigo.es}}

\textit{Introduction}---Improving the performance of practical quantum key distribution (QKD)~\cite{portmann} requires tight statistical inference, which keeps the data block sizes small~\cite{lim,tomamichel,sharp} and maximizes the secret key throughput.
In security proofs based on phase-error estimation~\cite{tomamichel,eur,leverrier,koashi}, the central statistical task is to upper bound the single-photon phase-error rate of the sifted key from the errors observed in a complementary sample of test data.
Since the test events are drawn at random from a common population of indistinguishable key and test events, this is an instance of random sampling without replacement, governed by the hypergeometric distribution.
Serfling's inequality~\cite{serfling} has traditionally been the standard tool for this task.
More recently, sharper finite statistics~\cite{ekert,sharp}, including the exact inversion of the hypergeometric tail and tight Chernoff-type bounds~\cite{sharp,hgtail}, have been developed for regimes with limited block sizes, such as satellite QKD~\cite{micius,geo,liao,beyond}. Such sharper bounds are already used in experiments emulating satellite links~\cite{padua}.

In practice, however, most satellite QKD missions use decoy-state BB84-like protocols~\cite{hwang,decoy,wang}, where the single-photon counts and test errors are not observed directly, but only estimated through confidence intervals from the intensity-resolved counts~\cite{lim,wiesemann}.
The same count then enters the phase-error rate expression in various places, and the simplest conservative choice, widely used today, takes the least favorable end of its confidence interval separately at each occurrence.
The analytical decoy-state bounds are built in the same way, by taking the least favorable end of each confidence interval on the intensity-resolved counts separately for each estimated quantity~\cite{lim,wiesemann,sharp}.
This is valid, but raises the natural question of whether a joint treatment of the counts could provide a tighter estimation.
Since each confidence bound is already known to be sharp~\cite{ekert,sharp}, further gains must come from treating the estimates jointly and accounting for the constraints between them.
This can both tighten the estimates and reduce the number of statistical bounds required, which lowers the total failure probability.

In this work, we prove that a phase-error threshold can be evaluated using just lower bounds on the single-photon sifted key and test counts and an upper bound on the single-photon test-error count.
For exact inversion of the hypergeometric tail, we also show that the resulting threshold is tight: it lies within a single phase error of the optimal threshold, obtained by considering all counts compatible with the decoy-state estimates.
In addition, we derive tight analytical decoy-state bounds that exploit the constraints relating the intensity and photon-number counts, thereby avoiding incompatible combinations of the least favorable interval ends.
We illustrate the resulting improvement in performance by comparing our bounds with standard analytical and state-of-the-art linear-programming analyses for decoy-state BB84.

\textit{Tight phase-error bound}---For concreteness, we consider the decoy-state BB84 protocol described in Sec.~II\,A of the Supplemental Material of Ref.~\cite{sharp}.
As is standard in decoy-state analyses~\cite{lim,wiesemann,tupkaryrmp}, a symmetry argument allows one to assume that Fock states are prepared on demand during transmission, and that the intensity settings are assigned to the detected signals only after detection. We refer to this as the counterfactual scenario~\cite{lim}.
Confidence intervals~\cite{lim,sharp} then turn the observed intensity-resolved counts into linear inequalities on the photon-number-resolved counts.
Solving them, either analytically~\cite{ma2005,lim} or via linear programming (LP)~\cite{geo}, yields the necessary bounds on the single-photon contributions.
Let $n_{1,\Z}$ and $n_{1,\X}$ denote the single-photon sifted key ($\Z$-basis) and test ($\X$-basis) counts, respectively, and let $m_{1,\X}$ be the number of single-photon test errors.
The decoy-state analysis can bound each of them from both sides, with constraints of the form $n_{1,\Z}^{\mathrm L}\overset{\varepsilon}{\le}n_{1,\Z}\overset{\varepsilon}{\le}n_{1,\Z}^{\mathrm U}$, where $\overset{\varepsilon}{\le}$ denotes an inequality that holds except with probability at most $\varepsilon$.
In what follows, we denote by $\phi_{1,\Z}$ the phase-error rate of the single-photon contributions within the sifted key.

We can treat the single-photon test events as a random sample of the single-photon population, consisting of both sifted key and test events.
For a population of $N$ events and a random sample of $n$ of them, with observed sample error fraction $p$, we denote by $\U^+_{N,n,\varepsilon}(p){}\ge p$ any nondecreasing confidence upper bound on the population error fraction with failure probability $\varepsilon$.
For our purposes, the population has size $N_1:=n_{1,\Z}+n_{1,\X}$, and the test sample has size $n_{1,\X}$ with $m_{1,\X}$ errors.
Since the single-photon phase errors in the sifted key are the population errors minus the test errors, one obtains the straightforward upper bound
\begin{equation}\label{eq:main-known}
    \phi_{1,\Z}\overset{\varepsilon}{<}\frac{N_1\U^+_{N_1,n_{1,\X},\varepsilon}
        \!\left(m_{1,\X}/n_{1,\X}\right)-m_{1,\X}}{n_{1,\Z}}.
\end{equation}
To apply Eq.~\eqref{eq:main-known} when $n_{1,\Z}$, $n_{1,\X}$, and $m_{1,\X}$ are unknown, one can replace each of their occurrences by the worst-case decoy-state bound at that occurrence, at the price of a looser bound and a larger failure probability~\cite{sharp}.
With $N_{1}^{\mathrm U}:=n_{1,\Z}^{\mathrm U}+n_{1,\X}^{\mathrm U}$, this gives the standard phase-error upper bound,
\begin{equation}\label{eq:main-published}
    \phi_{1,\Z}^{\mathrm U,\mathrm{std}}
    :=\frac{N_{1}^{\mathrm U}\U^+_{N_{1}^{\mathrm U},n_{1,\X}^{\mathrm L},\varepsilon}
        \!\left(m_{1,\X}^{\mathrm U}/n_{1,\X}^{\mathrm L}\right)-m_{1,\X}^{\mathrm L}}
    {n_{1,\Z}^{\mathrm L}}.
\end{equation}
This equation uses both ends of each decoy-state interval, that is, six decoy-state bounds in total.
Here, we show that one end of each interval suffices for Eq.~\eqref{eq:main-known}, by evaluating the bound at the integer counts
\begin{equation}\label{eq:main-rounding}
    k^{\mathrm L}:=\lceil n_{1,\Z}^{\mathrm L}\rceil,\qquad
    t^{\mathrm L}:=\lceil n_{1,\X}^{\mathrm L}\rceil,\qquad
    e^{\mathrm U}:=\lfloor m_{1,\X}^{\mathrm U}\rfloor.
\end{equation}
\begin{samepage}
    \begin{proposition}\label{prop:main-joint}
        Suppose $n_{1,\Z}\ge k^{\mathrm L}{}\ge1$, $n_{1,\X}\ge t^{\mathrm L}{}\ge1$, and $m_{1,\X}\le e^{\mathrm U}$ hold simultaneously, except with probability at most $\varepsilon_{\rm dec}$, and define the joint phase-error threshold
        \begin{equation}\label{eq:main-joint}
            \displaystyle
            \phi_{1,\Z}^{\mathrm U,\mathrm{joint}}
            :=\frac{\left\lceil(k^{\mathrm L}+t^{\mathrm L})
                \U^+_{k^{\mathrm L}+t^{\mathrm L},t^{\mathrm L},\varepsilon}
                \!\left(e^{\mathrm U}/t^{\mathrm L}\right)-e^{\mathrm U}\right\rceil}
            {k^{\mathrm L}}.
        \end{equation}
        Then
        \begin{equation}\label{eq:main-failure}
            \phi_{1,\Z}\overset{\varepsilon_{\rm dec}+\varepsilon}{\le}\phi_{1,\Z}^{\mathrm U,\mathrm{joint}}.
        \end{equation}
    \end{proposition}
\end{samepage}

We prove Proposition~\ref{prop:main-joint} in the Supplemental Material (SM)~\cite{sm} and outline its idea here.
Let $\HG(N,K,n)$ be the number of errors in a uniformly random sample of $n$ events from $N$ events containing $K$ errors.
We call an integer triple $(k,t,e)$ of possible values of $(n_{1,\Z},n_{1,\X},m_{1,\X})$ compatible if $k\ge k^{\mathrm L}$, $t\ge t^{\mathrm L}$, and $0\le e\le e^{\mathrm U}$.
A phase-error rate $q$ is rejected for it if $\Pr[\HG(k+t,e+h,t)\le e]\le\varepsilon$ for all phase-error counts $h{}>{}kq$, and a valid threshold must be rejected for every compatible triple.
Since every integer $h>kq$ satisfies $h\ge\lfloor kq\rfloor+1\ge\lceil kq\rceil$ and this probability does not increase with $h$, it suffices that the condition holds at $h=\lceil kq\rceil$.
Monotonicity arguments in $k$, $t$, and $e$ then show that the reference triple $(k^{\mathrm L},t^{\mathrm L},e^{\mathrm U})$ is the worst case,
\begin{equation}\label{eq:main-comparison}
    \begin{split}
         & \Pr[\HG(k+t,e+\lceil kq\rceil,t)\le e]                                                                     \\
         & \quad\le\Pr[\HG(k^{\mathrm L}+t^{\mathrm L},e^{\mathrm U}+k^{\mathrm L}q,t^{\mathrm L})\le e^{\mathrm U}],
    \end{split}
\end{equation}
for $e^{\mathrm U}/t^{\mathrm L}\le q<1$ with $k^{\mathrm L}q$ an integer.
One can readily check that $q=\phi_{1,\Z}^{\mathrm U,\mathrm{joint}}$ meets these conditions and makes the right-hand side of Eq.~\eqref{eq:main-comparison} at most $\varepsilon$, so it is rejected for every compatible triple.

\begin{figure}[t]
    \centering
    \includegraphics[width=\columnwidth]{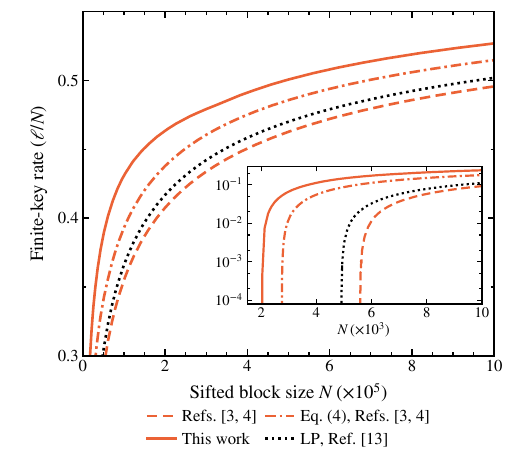}
    \caption{Finite-key rate $\ell/N$ versus sifted block size $N$ for the decoy-state BB84 protocol, where $\ell$ is the secret key length and $N$ is the total number of sifted detections.
        All curves use the Clopper--Pearson bound $\U^+=\CP^+$ of Eq.~\eqref{eq:main-cp}, the Poisson-binomial bounds of Bancal and Sekatski~\cite{bancal} for the decoy-state estimates, as in Ref.~\cite[SM Eq.~(18)]{sharp}, and the key length of Eq.~\eqref{eq:main-ell}.
        The dashed curve uses the standard phase-error bound of Eq.~\eqref{eq:main-published} with the decoy-state bounds of Ref.~\cite{lim} and $\varepsilon=\epsilon_{\rm PE}/16$.
        The dash-dotted curve uses Eq.~\eqref{eq:main-joint} with the decoy-state bounds of the dashed curve and $\varepsilon=\epsilon_{\rm PE}/13$. The solid curve uses Eq.~\eqref{eq:main-joint} with the bounds of Eqs.~\eqref{eq:main-key-lower}--\eqref{eq:main-eprime} and~\eqref{eq:main-G} and $\varepsilon=\epsilon_{\rm PE}/8$.
        The dotted curve uses Eq.~\eqref{eq:main-published} with the LP bounds of Ref.~\cite{geo} and $\varepsilon=\epsilon_{\rm PE}/21$.
        All curves share the physical inputs and the security parameters $\epsilon_{\rm cor}=\epsilon_{\rm PA}=\epsilon_{\rm PE}=10^{-8}$, so that $\epsilon_{\rm sec}=2\times10^{-8}$. The intensities, their probabilities, and the basis probability are optimized separately for each curve.
        The inset shows the small-block-size regime.}
    \label{fig:main-rates}
\end{figure}

\textit{Tightness of the exact bound}---Since Eq.~\eqref{eq:main-comparison} is only an upper bound on the tail, a smaller rate may also be rejected for every compatible triple.
The threshold in Eq.~\eqref{eq:main-joint} is nondecreasing in $\U^+$, so it is smallest for the exact Clopper--Pearson bound $\CP^+_{N,n,\varepsilon}(p)$~\cite[Eq.~(9)]{sharp}, given by
\begin{equation}\label{eq:main-cp}
    \min\{x\ge p\,|\,Nx\in\mathbb Z,\ \Pr[\HG(N,Nx,n)\le np]\le\varepsilon\},
\end{equation}
and $\CP^+_{N,n,\varepsilon}(p):=(N+1)/N$ if this set is empty.
In the SM~\cite{sm}, we show that the optimal threshold $\phi_{1,\Z}^{\rm opt}$, the smallest rate in $[e^{\mathrm U}/t^{\mathrm L},1)$ rejected for every compatible triple, satisfies
\begin{equation}\label{eq:main-gap}
    \phi_{1,\Z}^{\mathrm U,\mathrm{joint}}\big|_{\U^+=\CP^+}-\frac{1}{k^{\mathrm L}}\le \phi_{1,\Z}^{\rm opt}\le\phi_{1,\Z}^{\mathrm U,\mathrm{joint}}\big|_{\U^+=\CP^+}.
\end{equation}
That is, Eq.~\eqref{eq:main-joint} is within a single phase error of the optimum at the reference key count $k^{\mathrm L}$.

\begingroup
\textit{Tight decoy-state bounds}---Proposition~\ref{prop:main-joint} takes the decoy-state bounds $n_{1,\Z}^{\mathrm L}$, $n_{1,\X}^{\mathrm L}$, and $m_{1,\X}^{\mathrm U}$ as inputs, so the resulting key rate also depends on how tight these bounds are and on their joint failure probability $\varepsilon_{\rm dec}$.
{
Both depend on the decoy-state analysis, analytical or based on linear programming, and on how the different failure probabilities are allocated.  For simplicity, here we assume a common failure probability $\varepsilon$ for each one-sided statistical bound.
For example,  with the bounds of Ref.~\cite{lim}, the single-photon sifted key-count and test-count lower bounds each have failure probability at most $5\varepsilon$, and the single-photon test-error upper bound at most $2\varepsilon$. Hence $\varepsilon_{\rm dec}={}12\varepsilon$, and Proposition~\ref{prop:main-joint} holds with failure probability $13\varepsilon$.
In contrast, Eq.~\eqref{eq:main-published} also uses upper bounds on the single-photon sifted key and test counts and a lower bound on the single-photon test errors. These raise $\varepsilon_{\rm dec}$ to $15\varepsilon$, so that Eq.~\eqref{eq:main-published} holds with failure probability $16\varepsilon$~\cite{sharp}.}

{    We now derive tighter analytical bounds with a smaller failure probability.
Consider three intensities $\gamma\in\{\mu,\nu,\omega\}$ with $\mu>\nu>\omega\ge0$, selected with probabilities $p_\gamma>0$, and let $n_{\Z,\gamma}$ be the number of sifted key detections with intensity $\gamma$, so that $N_\Z=\sum_\gamma n_{\Z,\gamma}$.
Let $\tau_j:=\sum_\gamma p_\gamma\mathrm e^{-\gamma}\gamma^j/j!$ be the probability that a pulse emitted by Alice contains $j$ photons.
In the counterfactual scenario, a $j$-photon detection carries intensity $\gamma$ with probability $p_{\gamma|j}{}:=p_\gamma\mathrm e^{-\gamma}\gamma^j/(j!\,\tau_j)$.
Conditioned on the numbers $n_{j,\Z}$ of $j$-photon sifted key detections, the counts $n_{\Z,\gamma}$ thus have expectations $n^*_{\Z,\gamma}$ satisfying~\cite{xu}
\begin{equation}\label{eq:main-mean}
    n_{\Z,\gamma}^{*}=\sum_{j\ge0}p_{\gamma|j}\,n_{j,\Z},\qquad
    \sum_\gamma n_{\Z,\gamma}^{*}=N_\Z.
\end{equation}
Since only the counts $n_{\Z,\gamma}$ are experimentally observed, we use confidence limits $n_{\Z,\gamma}^{\pm}$ on these expectations, such as the Poisson-binomial or Chernoff bounds of Ref.~\cite[SM~II\,B]{sharp}, each failing with probability at most $\varepsilon$.
Combining the linear relations in Eq.~\eqref{eq:main-mean} with their normalization, we show in the SM~\cite{sm} that $n_{1,\Z}\overset{2\varepsilon}{\ge}n_{1,\Z}^{\mathrm L}$, with
\begin{equation}\label{eq:main-key-lower}
    n_{1,\Z}^{\mathrm L}:=(a_\nu+a_\mu)\,n_{\Z,\nu}^{-}-(a_\omega-a_\mu)\,n_{\Z,\omega}^{+}-a_\mu N_\Z
\end{equation}
if $a_\omega\ge a_\mu$, and the same expression with $\mu$ and $\omega$ interchanged otherwise, where
\begin{equation}\label{eq:main-a}
    a_\gamma:=\frac{\tau_1\mathrm e^{\gamma}}{p_\gamma}\,
    \frac{\gamma'^2-\gamma''^2}{(\mu-\nu)(\nu-\omega)(\mu-\omega)}.
\end{equation}
Here, $\gamma\in\{\mu,\nu,\omega\}$, and $\gamma'>\gamma''$ are the other two intensities.
Since the exact normalization $N_\Z$ takes the place of one of the confidence limits, Eq.~\eqref{eq:main-key-lower} avoids the statistical slack of that limit.
Substituting $\X$ for $\Z$ gives the single-photon test-count bound $n_{1,\X}^{\mathrm L}$ with the same failure probability.

For the test errors, let $m_{\X,\gamma}$ be the number of test errors with intensity $\gamma$, with total $M_\X$, and let $m_{\X,\gamma}^{\pm}$ be the corresponding confidence limits.
Using only $m_{\X,\nu}^{+}$, $m_{\X,\omega}^{-}$, and $M_\X$, we show in the SM~\cite{sm} that
\begin{equation}\label{eq:main-error-upper}
    \begin{split}
        m_{1,\X}\overset{2\varepsilon}{\le}m_{1,\X}^{\mathrm U}:=\bigg\lfloor\min\bigg\{ & M_\X,\ \frac{m_{\X,\nu}^{+}}{p_{\nu|1}},\ \frac{p_{\omega|0}M_\X-m_{\X,\omega}^{-}}{p_{\omega|0}-p_{\omega|1}},                                         \\
                                                                                         & \frac{\tau_1}{\nu-\omega}\Big(\frac{\mathrm e^{\nu}}{p_\nu}m_{\X,\nu}^{+}-\frac{\mathrm e^{\omega}}{p_\omega}m_{\X,\omega}^{-}\Big)\bigg\}\bigg\rfloor.
    \end{split}
\end{equation}
The last entry is the error upper bound of Refs.~\cite{lim,sharp}, so Eq.~\eqref{eq:main-error-upper} is never looser than that bound.

Equations~\eqref{eq:main-key-lower} and \eqref{eq:main-error-upper} already provide the inputs needed for Proposition~\ref{prop:main-joint}.
However, we can tighten the estimation further because the least favorable values of $n_{1,\X}$ and $m_{1,\X}$ cannot occur together.
For a fixed number of test errors, the more of them come from single photons, the fewer come from vacuum detections, which limits the number of vacuum test detections and forces a larger single-photon test count.
Each vacuum detection produces an error with probability $1/2$, so Hoeffding's inequality~\cite{hoeffding} applied to the $m_{0,\X}$ vacuum test errors gives $n_{0,\X}\overset{\varepsilon}{\le}\mathcal V_\varepsilon(m_{0,\X})$, a confidence upper bound on the number of vacuum test detections, with
\begin{equation}\label{eq:main-V}
    \mathcal V_\varepsilon(m):=2m+\ln\frac{1}{\varepsilon}+\sqrt{4m\ln\frac{1}{\varepsilon}+\ln^2\frac{1}{\varepsilon}}.
\end{equation}
Since $m_{0,\X}\le M_\X-m_{1,\X}$ and $\mathcal V_\varepsilon$ is nondecreasing, this gives $n_{0,\X}\overset{\varepsilon}{\le}\mathcal V_\varepsilon(M_\X-m_{1,\X})$.
Together with $n_{0,\X}\le N_\X-n_{1,\X}\le N_\X-m_{1,\X}$, we obtain $n_{0,\X}\overset{\varepsilon}{\le}\mathcal N_{0,\X}(m_{1,\X}):=\min\{N_\X-m_{1,\X},\,\mathcal V_\varepsilon(M_\X-m_{1,\X})\}$.
Combining this with $n_{\X,\mu}^{+}$ and the normalization, we show in the SM~\cite{sm} that $n_{1,\X}\overset{2\varepsilon}{\ge}\mathcal N_{1,\X}(m_{1,\X})$, with
\begin{equation}\label{eq:main-test-coupled}
    \begin{split}
        \mathcal N_{1,\X}(m):=\max\bigg\{ & m,\ \bigg\lceil\frac{p_{\mu|2}N_\X-n_{\X,\mu}^{+}}{p_{\mu|2}-p_{\mu|1}}                   \\
                                          & -\frac{p_{\mu|2}-p_{\mu|0}}{p_{\mu|2}-p_{\mu|1}}\,\mathcal N_{0,\X}(m)\bigg\rceil\bigg\}.
    \end{split}
\end{equation}
Using Eqs.~\eqref{eq:main-error-upper} and~\eqref{eq:main-test-coupled}, we show in the SM~\cite{sm} that Eq.~\eqref{eq:main-failure} holds with $t^{\mathrm L}$ and $e^{\mathrm U}$ in Eq.~\eqref{eq:main-joint} replaced by $\mathcal N_{1,\X}(0)$ and the effective test-error count
\begin{equation}\label{eq:main-eprime}
    \begin{split}
        e':=\bigg\lceil\max\bigg\{ & m_{1,\X}^{\mathrm U}-\frac{\mathcal N_{1,\X}(m_{1,\X}^{\mathrm U})-\mathcal N_{1,\X}(0)}{\sigma},             \\
                                   & \frac{\mathcal N_{1,\X}(0)\,m_{1,\X}^{\mathrm U}}{\mathcal N_{1,\X}(m_{1,\X}^{\mathrm U})}\bigg\}\bigg\rceil,
    \end{split}
\end{equation}
respectively, where $\sigma:=\lceil4(p_{\mu|2}-p_{\mu|0})/(p_{\mu|2}-p_{\mu|1})\rceil$.

\textit{Secret key rate}---Using the leftover hash lemma of Ref.~\cite{trt}, the key length is
\begin{equation}\label{eq:main-ell}
    \ell:=\left\lfloor G^{\rm th}-\lambda_{\rm EC}-\log_2\frac{4}{3\epsilon_{\rm cor}\epsilon_{\rm PA}^2}\right\rfloor,
\end{equation}
where $G^{\rm th}$ is the threshold of the parameter-estimation test described below, $\lambda_{\rm EC}$ is the error-correction leakage, $\epsilon_{\rm cor}$ the correctness parameter, and $\epsilon_{\rm PA}$ the failure probability of privacy amplification. The secrecy parameter is $\epsilon_{\rm sec}=\epsilon_{\rm PA}+\epsilon_{\rm PE}$~\cite{sm}, where $\epsilon_{\rm PE}$ is the total failure probability of the statistical bounds used in parameter estimation.
Parameter estimation succeeds only if $\phi_{1,\Z}^{\mathrm U,\mathrm{joint}}\le\phi_{1,\Z}^{\rm th}$ and $G^{\mathrm L}\ge G^{\rm th}$ for preset thresholds $\phi_{1,\Z}^{\rm th}{}\le1/2$ and $G^{\rm th}$, where $G^{\mathrm L}$ is a lower bound on $n_{0,\Z}+\beta\,n_{1,\Z}$ with $\beta:=1-h_2(\phi_{1,\Z}^{\rm th})$ and $h_2$ the binary entropy function~\cite{varlen}.
\space One can bound the two terms of $n_{0,\Z}+\beta\,n_{1,\Z}$ separately, using $n_{1,\Z}^{\mathrm L}$ of Eq.~\eqref{eq:main-key-lower} and the standard vacuum bound~\cite[Eq.~(2)]{lim}.
However, this requires using $n_{\Z,\nu}^{-}$ and $n_{\Z,\nu}^{+}$, \textit{i.e.}, the separate bounds assume opposite ends of the same confidence interval.
Instead, we bound the sum jointly and show in the SM~\cite{sm} that $n_{0,\Z}+\beta\,n_{1,\Z}\overset{3\varepsilon}{\ge}G^{\mathrm L}$, with
\begin{equation}\label{eq:main-G}
    \begin{split}
        G^{\mathrm L}:=\beta\,n_{1,\Z}^{\mathrm L}+\max\{0,\, & \lambda(b_\omega n_{\Z,\omega}^{-}-b_\nu n_{\Z,\nu}^{-}) \\
                                                                     & +\kappa(n_{\Z,\omega}^{+}-n_{\Z,\omega}^{-})\},
    \end{split}
\end{equation}
where $b_\gamma:=\tau_0\mathrm e^{\gamma}\gamma'/[p_\gamma(\nu-\omega)]$ for $\gamma\in\{\nu,\omega\}$, with $\gamma'$ the other of these two intensities, $\lambda:=\min\{1,\,\beta(a_\nu+\min\{a_\mu,a_\omega\})/b_\nu\}$, and $\kappa:=\min\{\lambda b_\omega,\,\beta\max\{0,\,a_\omega-a_\mu\}\}$.
For $\lambda=1$, this bound is never below the separate bounds.

In total, Eqs.~\eqref{eq:main-key-lower}, \eqref{eq:main-error-upper}, and \eqref{eq:main-test-coupled} each fail with probability at most $2\varepsilon$.
Hence $\varepsilon_{\rm dec}=6\varepsilon$, and Eq.~\eqref{eq:main-failure} holds with failure probability $7\varepsilon$.
Equation~\eqref{eq:main-G} adds $\varepsilon$, so all bounds together fail with probability at most $8\varepsilon$.}

The SM~\cite{sm} also derives the corresponding bounds for two-intensity protocols~\cite{wiesemann,rusca}, where the normalization and the joint bounds apply similarly.
\endgroup

\textit{QKD simulations}---To quantify the practical impact of these results, we compare the key rates $\ell/N$ of decoy-state BB84 under the standard analysis, \textit{i.e.}, Eq.~\eqref{eq:main-published} and the decoy-state bounds of Ref.~\cite{lim}, and under our analysis, \textit{i.e.}, Eq.~\eqref{eq:main-joint} and the bounds of Eqs.~\eqref{eq:main-key-lower}--\eqref{eq:main-eprime} and~\eqref{eq:main-G}.
Both analyses use the key length of Eq.~\eqref{eq:main-ell}, and the standard analysis bounds the two terms of $n_{0,\Z}+\beta\,n_{1,\Z}$ separately.
We adopt the protocol and channel model of Ref.~\cite{sharp}, with the expected detection and error counts of the model as inputs to the decoy-state bounds. For completeness, this model is summarized in the SM~\cite{sm}.
In this protocol, Alice uses the same three intensities in both bases, $\mu$, $\nu$, and $\omega=10^{-4}$, and Alice and Bob select the $\Z$ ($\X$) basis for key extraction (parameter estimation) with probability $q_\Z$ ($q_\X=1-q_\Z$).
As in Ref.~\cite{sharp}, the protocol fixes the sifted block sizes in advance, and we take $N_\Z=Nq_\Z^2/(q_\Z^2+q_\X^2)$ and $N_\X=N-N_\Z$ for a total sifted block size $N$.

We consider a system loss of $40$ dB, a dark-count probability of $10^{-7}$ for each of Bob's detectors, a misalignment error rate of $10^{-2}$, and an error-correction leakage of $1.2N_\Z h_2(\theta)$, where $\theta$ is the expected bit error rate of the sifted key, averaged over the three intensities.
Such a system loss is typical of satellite-to-ground links~\cite{liao,jinan,rmp}, where the short passes also limit the block size, background light can raise the noise~\cite{jinan}, and the moving satellite rotates the polarization reference frame, which adds sizable misalignment errors~\cite{liao,jinan}.
To compute the secret key length, we assume that the thresholds $\phi_{1,\Z}^{\rm th}$ and $G^{\rm th}$ take the values at the expected detection and error counts of the model~\mbox{\cite{thresholds}}.
We set $\epsilon_{\rm PE}=\epsilon_{\rm PA}=\epsilon_{\rm cor}=10^{-8}$, so that $\epsilon_{\rm sec}=2\times10^{-8}$.

We also compare our bounds with the state-of-the-art LP bounds of Ref.~\cite{geo}.
These LP bounds use the upper and lower confidence limits on all three intensity-resolved counts, the normalization in Eq.~\eqref{eq:main-mean}, and an upper bound on the number of transmitted pulses above a photon-number cutoff~\cite{geo}.
\space We additionally lower bound $n_{0,\Z}$ by minimizing it separately over the same feasible region as $n_{1,\Z}$.
\space \space Together with Eq.~\eqref{eq:main-published}, the LP approach uses 21 statistical bounds~\cite{geo}.
The LP approach treats the test detections and the test errors in separate programs, so it does not use the link between the vacuum test detections and the test errors.

The results are shown in Fig.~\ref{fig:main-rates}. The curves in this figure differ only in the phase-error and decoy-state bounds.
The dashed curve uses the standard phase-error bound of Eq.~\eqref{eq:main-published} and the decoy-state bounds of Ref.~\cite[Eqs.~(2)--(4)]{lim}.
The dash-dotted curve replaces only the phase-error bound with Eq.~\eqref{eq:main-joint}, which reduces the number of statistical bounds from 16 to 13.
The solid curve shows our full analysis, further replacing the decoy-state bounds with Eqs.~\eqref{eq:main-key-lower}--\eqref{eq:main-eprime} and~\eqref{eq:main-G} and reducing this number to eight.
The dotted curve uses the LP bounds described above.
The SM~\cite{sm} also shows the curves with the relaxed bound $\Gamma^+$ of Ref.~\cite[Eq.~(3)]{sharp}.

We find that the smallest block size that yields a positive key drops by about $63\%$ from the dashed to the solid curve.
Using the phase-error bound given by Eq.~\eqref{eq:main-joint} already gives about $51\%$ improvement (dash-dotted curve).
At fixed block size, the solid curve exceeds the dashed one by about $160\%$ at $N=10^4$, $21\%$ at $N=10^5$, and $6\%$ at $N=10^6$.
Such block sizes were used in recent experiments emulating satellite passes, where a smaller block size shortens the time needed to distill each key~\cite{padua}.
Our analysis also exceeds the LP analysis at every sampled block size where both yield a positive key.
It lowers the minimum block size for positive key generation by about $58\%$, and raises the key rate by about $113\%$ at $N=10^4$ and $18\%$ at $N=10^5$.
The SM~\cite{sm} extends this comparison over a broader range of losses and dark-count probabilities, for different misalignment error rates and block sizes, and for two intensities. There, our analysis also includes a bound on the multiphoton counts, which improves the key rate at low loss.

\textit{Conclusions}---We have shown that, in decoy-state QKD, the phase-error rate can be upper bounded by checking a single hypergeometric tail at one set of reference counts.
Importantly, Proposition~\ref{prop:main-joint} holds for any confidence upper bound $\U^+$, and thus for closed-form tail bounds and exact inversion alike.
With exact inversion of the hypergeometric tail, the resulting threshold lies within a single phase error of its optimal value.
Additionally, we have derived tight analytical decoy-state bounds that outperform previous analyses. For a typical satellite channel, these analytical results combined reduce the minimum block size for positive key generation by about $63\%$ at the same security level, and Proposition~\ref{prop:main-joint} alone by about $51\%$. They also outperform a state-of-the-art LP analysis.

\textit{Acknowledgments}---We thank Feng-Yu Lu and Xiang Wang for initiating discussions on the decoy-state figures of Ref.~\cite{sharp}.
This work was supported by the European Union's Horizon Europe Framework Programme under the Marie Sk{\l}odowska-Curie Grant No.~101072637 (Project QSI), the Galician Regional Government (consolidation of research units: atlanTTic), the Spanish Ministry of Science, Innovation and Universities (MICIU), the Fondo Europeo de Desarrollo Regional (FEDER) through the grant No.~PID2024-162270OB-I00, the European Union's Horizon Europe Framework Programme under the project ``Quantum Secure Networks Partnership'' (QSNP, grant agreement No.~101114043), the European Union under the Project IberianQCI (grant 101249593), and the ``Programa de Cooperaci\'on Interreg VI-A Espa\~na--Portugal'' (POCTEP) 2021--2027 through the project QUANTUM IBER\_IA.
V.Z. acknowledges financial support from the Xunta de Galicia (Conseller\'ia de Educaci\'on, Ciencia, Universidades e Formaci\'on Profesional) through a Xunta de Galicia Postdoctoral Fellowship (No.~ED481B-2026-091).
AI models from OpenAI, Anthropic, and Google were used in preparing this work, and the authors take full responsibility for its content.


\begin{thebibliography}{99}
\bibitem{varlen}
    The phase-error and decoy-state bounds derived here can also be applied in variable-length protocols, which do not require preset threshold values~\cite{tupkary}.
\bibitem{thresholds}
    As in Ref.~\cite{sharp}, this choice ignores the statistical fluctuations of the observed counts, so the protocol would abort often even for the modeled channel. In practice, the thresholds are set from channel monitoring.
\end{thebibliography}
\end{document}


\title{Supplemental Material: Tight Analytical Bounds for Decoy-State Quantum Key Distribution}
\author{Vaisakh Mannalath$^{\dagger}$}
\author{V\'ictor Zapatero$^{\ddagger}$}
\author{Xoel Sixto}
\author{Marcos Curty}
\affiliation{Vigo Quantum Communication Center, University of Vigo, Vigo E-36310, Spain}
\affiliation{Escuela de Ingenier\'ia de Telecomunicaci\'on, Department of Signal Theory and Communications, University of Vigo, Vigo E-36310, Spain}
\affiliation{AtlanTTic Research Center, University of Vigo, Vigo E-36310, Spain}

\maketitle
{\renewcommand{\thefootnote}{$\dagger$}\footnotetext{Contact author: vmannalath@vqcc.uvigo.es}}
{\renewcommand{\thefootnote}{$\ddagger$}\footnotetext{Contact author: vzapatero@vqcc.uvigo.es}}

This Supplemental Material contains the full proof of Proposition~1 of the main text and of its tightness, Eq.~(8), the derivation of the key length of Eq.~(16), the derivations of the decoy-state bounds of Eqs.~(10)--(15) and (17), and their two-intensity counterparts. It also compares our key rates with those of the linear-programming (LP) analysis of the main text over a broader range of channels.
Throughout, ``SM'' refers to the Supplemental Material of Ref.~\cite{sharp}, whose equations we cite by their published numbers. Equations, sections, figures, propositions, lemmas, and corollaries of this document carry the prefix S.

\section{Joint phase-error bound}\label{sec:joint}
Let $k$ and $t$ denote possible values of the single-photon detection counts $n_{1,\Z}$ and $n_{1,\X}$ in the sifted key and test data, respectively. Let $e$ and $h$ denote the corresponding numbers of test errors and phase errors, $m_{1,\X}$ and $m_{1,\Z}^{\ph}$.
For integer counts $k,t\ge1$, $0\le e\le t$, and $0\le h\le k$, consider a uniformly random key sample of size $k$ drawn from $k+t$ events containing $e+h$ errors, and let $\HG(k+t,e+h,k)$ be the number of errors in this sample.
At least $h$ errors in the key sample is equivalent to at most $e$ errors in the complementary test sample:
\begin{equation}\label{eq:integer-tail}
    \Pp\!\left[\HG(k+t,e+h,k)\ge h\right]
    =\Pp[\HG(k+t,e+h,t)\le e].
\end{equation}
In what follows, we refer to this probability simply as the tail.
Our goal is to derive a threshold value $q$ on the phase-error rate such that every phase-error count $h$ with $h/k\ge q$ has tail at most $\varepsilon$ at the actual $k$, $t$, and $e$.
Since these counts are unknown, $q$ must be computed from their decoy-state bounds.
Below, $\mathcal U^+_{N,n,\varepsilon}(p)\ge p$ denotes any nondecreasing $(1-\varepsilon)$-confidence upper bound on the population error rate, given an observed error rate $p$ in a uniformly random sample of $n$ out of $N$ events. That is, $\Pp[\HG(N,Nx,n)\le np]\le\varepsilon$ for every population error rate $x\ge\mathcal U^+_{N,n,\varepsilon}(p)$ with $Nx$ an integer.
With this notation, the standard upper bound on the phase-error rate, used in Ref.~\cite{sharp}, is
\begin{equation}\label{eq:published-bound}
    \phi_{1,\Z}^{\mathrm U,\mathrm{std}}
    \mathrel{:=}\frac{(n_{1,\Z}^{\mathrm U}+n_{1,\X}^{\mathrm U})
        \mathcal U^+_{n_{1,\Z}^{\mathrm U}+n_{1,\X}^{\mathrm U},n_{1,\X}^{\mathrm L},\varepsilon}
        \left(m_{1,\X}^{\mathrm U}/n_{1,\X}^{\mathrm L}\right)-m_{1,\X}^{\mathrm L}}
    {n_{1,\Z}^{\mathrm L}},
\end{equation}
where $n_{1,\Z}^{\mathrm L}$, $n_{1,\Z}^{\mathrm U}$, $n_{1,\X}^{\mathrm L}$, $n_{1,\X}^{\mathrm U}$, $m_{1,\X}^{\mathrm L}$, and $m_{1,\X}^{\mathrm U}$ are the decoy-state bounds, for example those of Ref.~\cite[Eqs.~(2)--(4)]{lim}, applied to both the counts and the test errors.
If these bounds hold, then $k\ge n_{1,\Z}^{\mathrm L}$, $t\ge n_{1,\X}^{\mathrm L}$, and $e\le m_{1,\X}^{\mathrm U}$ imply $k\ge k^{\mathrm L}\mathrel{:=}\lceil n_{1,\Z}^{\mathrm L}\rceil$, $t\ge t^{\mathrm L}\mathrel{:=}\lceil n_{1,\X}^{\mathrm L}\rceil$, and $0\le e\le e^{\mathrm U}\mathrel{:=}\lfloor m_{1,\X}^{\mathrm U}\rfloor$, since $k$, $t$, and $e$ are integers.
We will now prove that, under the conditions of Proposition~1 of the main text, a valid joint phase-error upper bound is
\begin{equation}\label{eq:intro-joint}
    \phi_{1,\Z}^{\mathrm U,\mathrm{joint}}
    \mathrel{:=}\frac{\left\lceil(k^{\mathrm L}+t^{\mathrm L})
        \mathcal U^+_{k^{\mathrm L}+t^{\mathrm L},t^{\mathrm L},\varepsilon}
        \left(e^{\mathrm U}/t^{\mathrm L}\right)-e^{\mathrm U}\right\rceil}
    {k^{\mathrm L}}.
\end{equation}

We first show that the tail cannot decrease when $e$ increases or $t$ decreases, so that
\begin{equation}\label{eq:test-error-comparison}
    \Pp[\HG(k+t,e+h,t)\le e]
    \le \Pp[\HG(k+t^{\mathrm L},e^{\mathrm U}+h,t^{\mathrm L})\le e^{\mathrm U}].
\end{equation}
Indeed, by Eq.~\eqref{eq:integer-tail}, at fixed $k$, $t$, and $h$, increasing $e$ turns non-error events into errors and cannot decrease the error count in any fixed key sample. At fixed $k$, $h$, and $e$, reducing $t$ removes non-error events while keeping the total error count $e+h$ unchanged, so a uniformly random key sample of size $k$ is at least as likely to contain $h$ or more errors.

Since Eq.~\eqref{eq:test-error-comparison} replaces the single-photon test and test-error counts by their bounds, one might be tempted to also replace $k$ by $k^{\mathrm L}$ and establish, for all $k\ge k^{\mathrm L}$ and $0\le h\le k^{\mathrm L}$,
\begin{equation}\label{eq:tempted}
    \Pp[\HG(k+t,e+h,t)\le e]
    \le\Pp[\HG(k^{\mathrm L}+t^{\mathrm L},e^{\mathrm U}+h,t^{\mathrm L})\le e^{\mathrm U}].
\end{equation}
This bound, however, does not hold in general. For instance, for $t=t^{\mathrm L}=8$, $e=e^{\mathrm U}=2$, $h=2$, $k^{\mathrm L}=5$, and $k=6$, the left-hand side is $\Pp[\HG(14,4,8)\le2]=85/143$, which exceeds the right-hand side $\Pp[\HG(13,4,8)\le2]=73/143$.
For any fixed rate $q$, on the other hand, one can show that
\begin{equation}\label{eq:rate-comparison}
    \Pp[\HG(k+t,e+\lceil kq\rceil,t)\le e]
    \le\Pp[\HG(k^{\mathrm L}+t^{\mathrm L},e^{\mathrm U}+k^{\mathrm L}q,t^{\mathrm L})\le e^{\mathrm U}]\text{,}
\end{equation}
as long as $e^{\mathrm U}/t^{\mathrm L}\le q<1$ and $k^{\mathrm L}q$ is an integer.
This is the content of Proposition~\ref{prop:joint-comparison} below.
Thus, our purpose is to find such a $q$ for which the right-hand side of Eq.~\eqref{eq:rate-comparison} is at most $\varepsilon$.
Since the tail is nonincreasing in $h$, every $h\ge\lceil kq\rceil$ then has tail at most $\varepsilon$, as required.
Among the rates $q$ for which $k^{\mathrm L}q$ is an integer, the smallest one satisfying these conditions is $q=h_0/k^{\mathrm L}$, with
\begin{equation}\label{eq:h0}
    h_0:=\min\Bigl\{h\in\{0,\ldots,k^{\mathrm L}\}:\ \frac h{k^{\mathrm L}}\ge\frac{e^{\mathrm U}}{t^{\mathrm L}},\ \Pp[\HG(k^{\mathrm L}+t^{\mathrm L},e^{\mathrm U}+h,t^{\mathrm L})\le e^{\mathrm U}]\le\varepsilon\Bigr\},
\end{equation}
provided the set is not empty and $h_0/k^{\mathrm L}<1$.
Here $h_0$ is the numerator of Eq.~\eqref{eq:intro-joint} with $\mathcal U^+=\CP^+$, the exact Clopper--Pearson bound~\cite{clopper} of Ref.~\cite[Eq.~(9)]{sharp}.
Note that any $\mathcal U^+$ that gives a numerator of at least $h_0$ at the same inputs yields a rate at least as large, which also meets our goal.
This includes every $(1-\varepsilon)$-confidence bound $\mathcal U^+$ one may consider for Eq.~\eqref{eq:published-bound}, since $\CP^+$ is the optimal confidence upper bound~\cite{buonaccorsi,weizhen}.
The following proposition states Eq.~\eqref{eq:rate-comparison} precisely.

\begin{proposition}\label{prop:joint-comparison}
    Let $k^{\mathrm L},t^{\mathrm L}\ge1$ and $0\le e^{\mathrm U}<t^{\mathrm L}$ be integers, and let $q$ be a rate with $e^{\mathrm U}/t^{\mathrm L}\le q<1$ and $k^{\mathrm L}q$ an integer.
    Then Eq.~\eqref{eq:rate-comparison} holds for every integer triple $(k,t,e)$ with $k\ge k^{\mathrm L}$, $t\ge t^{\mathrm L}$, and $0\le e\le e^{\mathrm U}$.
\end{proposition}

By Eq.~\eqref{eq:test-error-comparison}, Eq.~\eqref{eq:rate-comparison} would follow if the tail at $h=\lceil kq\rceil$ were nonincreasing in $k$.
It need not be, because $\lceil kq\rceil$ changes in integer steps.
Thus, to obtain a monotonicity argument, we first define, for integers $k,t\ge1$, $0\le e<t$, and a rate $0\le q\le1$, with $j\mathrel{:=}\lfloor kq\rfloor$ and $a\mathrel{:=}kq-j$, the interpolated tail
\begin{equation}\label{eq:reference-tail}
    \mathcal R_{k,t}(e;q)
    :=(1-a)\Pp[\HG(k+t,e+j,t)\le e]
    +a\Pp[\HG(k+t,e+j+1,t)\le e],
\end{equation}
and establish the argument for it in Lemma~\ref{lem:reference}.
As we will see, this argument readily implies Proposition~\ref{prop:joint-comparison}.

\begin{lemma}\label{lem:reference}
    Let $k,t\ge1$ and $e$ be integers with $0\le e/t\le q<1$.
    Then
    \begin{equation}\label{eq:key-monotonicity}
        \mathcal R_{k+1,t}(e;q)\le\mathcal R_{k,t}(e;q).
    \end{equation}
\end{lemma}

We prove Lemma~\ref{lem:reference} in Sec.~\ref{sec:key-comparison}.
\begin{proof}[Proof of Proposition~\ref{prop:joint-comparison}]
    As $q<1$, $\lceil kq\rceil\le k$.
    Since the tail is nonincreasing in $h$, every integer $0\le h\le k$ with $h/k\ge q$ satisfies
    \begin{equation}\label{eq:actual-to-reference}
        \Pp[\HG(k+t,e+h,t)\le e]\le\mathcal R_{k,t}(e;q).
    \end{equation}
    Combining Eqs.~\eqref{eq:test-error-comparison} and \eqref{eq:actual-to-reference} at $h=\lceil kq\rceil$ with Lemma~\ref{lem:reference}, applied at key counts $k^{\mathrm L},\dots,k-1$, gives
    \begin{equation}\label{eq:endpoint-chain}
        \begin{split}
            \Pp[\HG(k+t,e+\lceil kq\rceil,t)\le e]
             & \le\mathcal R_{k,t^{\mathrm L}}(e^{\mathrm U};q)
            \le\mathcal R_{k^{\mathrm L},t^{\mathrm L}}(e^{\mathrm U};q)                                           \\
             & =\Pp[\HG(k^{\mathrm L}+t^{\mathrm L},e^{\mathrm U}+k^{\mathrm L}q,t^{\mathrm L})\le e^{\mathrm U}].
        \end{split}
    \end{equation}
    The equality holds because $k^{\mathrm L}q$ is an integer, so $a=0$ in Eq.~\eqref{eq:reference-tail}.
\end{proof}

\par
    Proposition~\ref{prop:joint-comparison} covers integer triples with $t\ge t^{\mathrm L}$ and $e\le e^{\mathrm U}$. Its conclusion also holds when the condition $e\le e^{\mathrm U}$ is replaced by the bound $e/t\le e^{\mathrm U}/t^{\mathrm L}$ on the test-error rate.
    \begin{corollary}\label{rem:rate}
        Let $k^{\mathrm L}$, $t^{\mathrm L}$, $e^{\mathrm U}$, and $q$ be as in Proposition~\ref{prop:joint-comparison}. Then Eq.~\eqref{eq:rate-comparison} holds for every integer triple $(k,t,e)$ with $k\ge k^{\mathrm L}$, $t\ge t^{\mathrm L}$, and $0\le e/t\le e^{\mathrm U}/t^{\mathrm L}$.
    \end{corollary}
    \begin{proof}
        For $e^{\mathrm U}=0$ we have $e=0$, and Corollary~\ref{rem:rate} reduces to Proposition~\ref{prop:joint-comparison}.
        By the symmetry of the hypergeometric distribution under exchanging the key and test samples and errors with non-errors, the replacement $(k^{\mathrm L},t,e,k^{\mathrm L}q)\to(t,k^{\mathrm L},k^{\mathrm L}-k^{\mathrm L}q,t-e)$ leaves the tail unchanged,
        \begin{equation}\label{eq:sample-exchange}
            \Pp[\HG(k^{\mathrm L}+t,e+k^{\mathrm L}q,t)\le e]=\Pp[\HG(k^{\mathrm L}+t,(k^{\mathrm L}-k^{\mathrm L}q)+(t-e),k^{\mathrm L})\le k^{\mathrm L}-k^{\mathrm L}q].
        \end{equation}
        For $e^{\mathrm U}\ge1$, $e/t\le e^{\mathrm U}/t^{\mathrm L}$ gives $(t-e)/t\ge1-e^{\mathrm U}/t^{\mathrm L}$, and $q\ge e^{\mathrm U}/t^{\mathrm L}$ gives $1-q\le1-e^{\mathrm U}/t^{\mathrm L}<1$. These are the conditions of Eq.~\eqref{eq:actual-to-reference} and Lemma~\ref{lem:reference} for the right side of Eq.~\eqref{eq:sample-exchange} at rate $1-e^{\mathrm U}/t^{\mathrm L}$. With Lemma~\ref{lem:reference} at key counts $t^{\mathrm L},\dots,t-1$, used at $(\ast)$, this gives
        \begin{equation}\label{eq:rate-reference}
            \begin{split}
                \Pp[\HG(k^{\mathrm L}+t,e+k^{\mathrm L}q,t)\le e]
                 & \overset{\eqref{eq:sample-exchange}}{=}\Pp[\HG(k^{\mathrm L}+t,(k^{\mathrm L}-k^{\mathrm L}q)+(t-e),k^{\mathrm L})\le k^{\mathrm L}-k^{\mathrm L}q]                                    \\
                 & \overset{\eqref{eq:actual-to-reference}}{\le}\mathcal R_{t,k^{\mathrm L}}(k^{\mathrm L}-k^{\mathrm L}q;1-e^{\mathrm U}/t^{\mathrm L})
                \overset{(\ast)}{\le}\mathcal R_{t^{\mathrm L},k^{\mathrm L}}(k^{\mathrm L}-k^{\mathrm L}q;1-e^{\mathrm U}/t^{\mathrm L})       \\
                 & \overset{\eqref{eq:reference-tail}}{=}\Pp[\HG(k^{\mathrm L}+t^{\mathrm L},(k^{\mathrm L}-k^{\mathrm L}q)+(t^{\mathrm L}-e^{\mathrm U}),k^{\mathrm L})\le k^{\mathrm L}-k^{\mathrm L}q] \\
                 & \overset{\eqref{eq:sample-exchange}}{=}\Pp[\HG(k^{\mathrm L}+t^{\mathrm L},e^{\mathrm U}+k^{\mathrm L}q,t^{\mathrm L})\le e^{\mathrm U}].
            \end{split}
        \end{equation}
        Combining Eq.~\eqref{eq:rate-reference} with Proposition~\ref{prop:joint-comparison}, with $(k^{\mathrm L},t,e)$ in place of $(k^{\mathrm L},t^{\mathrm L},e^{\mathrm U})$, which applies since $e/t\le e^{\mathrm U}/t^{\mathrm L}\mathrel{\le}q$, gives Eq.~\eqref{eq:rate-comparison}.
    \end{proof}
\par

By Proposition~\ref{prop:joint-comparison} and Corollary~\ref{rem:rate}, Eq.~\eqref{eq:intro-joint} is a valid phase-error upper bound, and it can replace Eq.~\eqref{eq:published-bound} in the failure-probability analysis of Ref.~\cite[SM Eqs.~(23)--(28)]{sharp}.
\subsection{Proof of Lemma~\ref{lem:reference}}\label{sec:key-comparison}
Write $\mathcal T_{k,t}(e;h)$ for the tail $\Pp[\HG(k+t,e+h,t)\le e]$, so that Eq.~\eqref{eq:reference-tail} reads
\begin{equation}\label{eq:reference-tail-T}
    \mathcal R_{k,t}(e;q)=(1-a)\,\mathcal T_{k,t}(e;j)+a\,\mathcal T_{k,t}(e;j+1),
    \qquad j=\lfloor kq\rfloor,\ a=kq-j.
\end{equation}
Fix $k$, $t$, and $e$ as in Lemma~\ref{lem:reference}, let $p\mathrel{:=}e/t<1$, and write $D(q)\mathrel{:=}\mathcal R_{k,t}(e;q)-\mathcal R_{k+1,t}(e;q)$.
We show that $D(q)\ge0$ for $p\le q\le1$, which proves Eq.~\eqref{eq:key-monotonicity}.

By Eq.~\eqref{eq:reference-tail-T}, $\mathcal R_{k,t}(e;q)$ and $\mathcal R_{k+1,t}(e;q)$ are linear between consecutive grid points $h/k$ and $h/(k+1)$, respectively, with $h$ an integer.
Their difference $D$ is therefore linear between consecutive points of the combined grid, ordered as
\begin{equation}\label{eq:grids}
    0<\frac1{k+1}<\frac1k<\frac2{k+1}<\frac2k<\cdots<\frac{k-1}{k}<\frac k{k+1}<1.
\end{equation}
On each segment between consecutive points, $D$ is nonnegative if it is nonnegative at both ends.
It therefore suffices to show that $D$ is nonnegative at the grid points $h/k$ and $h/(k+1)$ in $[p,1]$ and at $p$, which closes the segment between $p$ and the first grid point to its right.
We do this first at the points $j/k$, then at the points $(j+1)/(k+1)$, and finally at $p$.

For $0\le j\le k$, the proof of Ref.~\cite[Lemma~11, pp.~20--21]{leboeuf} gives
\begin{equation}\label{eq:first-difference}
    d_j:=\mathcal T_{k+1,t}(e;j)-\mathcal T_{k+1,t}(e;j+1)
    =\frac{\binom{e+j}{e}\binom{k+t-e-j}{t-e-1}}{\binom{k+t+1}{t}}>0\text{,}
\end{equation}
and
\begin{equation}\label{eq:tail-difference}
    \frac{j}{k+1}\,d_j=\mathcal T_{k+1,t}(e;j)-\mathcal T_{k,t}(e;j).
\end{equation}
For $0\le j\le k-1$,
\begin{equation}\label{eq:difference-ratio}
    \frac{d_{j+1}}{d_j}
    =\frac{(j+e+1)(k-j+1)}{(j+1)(k+t-j-e)}.
\end{equation}
By Eq.~\eqref{eq:reference-tail-T}, we have that
\begin{equation}\label{eq:D-in-T}
    D(q)=(1-a)\,\mathcal T_{k,t}(e;j)+a\,\mathcal T_{k,t}(e;j+1)-(1-b)\,\mathcal T_{k+1,t}(e;i)-b\,\mathcal T_{k+1,t}(e;i+1),
\end{equation}
where $j$ and $a$ are as in Eq.~\eqref{eq:reference-tail-T}, $i\mathrel{:=}\lfloor(k+1)q\rfloor$, and $b\mathrel{:=}(k+1)q-i$.

We first consider the grid points $j/k$.
At $q=j/k$, $kq=j$ is an integer, so $a=0$ and the term with $\mathcal T_{k,t}(e;j+1)$ in Eq.~\eqref{eq:D-in-T} drops out.
Using Eqs.~\eqref{eq:first-difference} and \eqref{eq:tail-difference}, we have
\begin{equation}\label{eq:old-grid}
    \begin{split}
        D\Bigl(\frac jk\Bigr)
         & =\mathcal T_{k,t}(e;j)-\Bigl(1-\frac jk\Bigr)\mathcal T_{k+1,t}(e;j)-\frac jk\,\mathcal T_{k+1,t}(e;j+1) \\
         & =\mathcal T_{k,t}(e;j)-\mathcal T_{k+1,t}(e;j)+\frac jk\,d_j
        =\frac{j\,d_j}{k(k+1)}\ge0,
        \qquad j=0,\ldots,k.
    \end{split}
\end{equation}

We now consider the grid points $(j+1)/(k+1)$.
By Eqs.~\eqref{eq:first-difference} and \eqref{eq:tail-difference}, for $0\le j\le k-1$, we obtain
\begin{equation}\label{eq:tail-substitution}
    \mathcal T_{k,t}(e;j)=\mathcal T_{k+1,t}(e;j+1)+\frac{k-j+1}{k+1}\,d_j,
    \qquad
    \mathcal T_{k,t}(e;j+1)=\mathcal T_{k+1,t}(e;j+1)-\frac{j+1}{k+1}\,d_{j+1}.
\end{equation}
At $q=(j+1)/(k+1)$, $(k+1)q=j+1$ is an integer, so $b=0$ and the term with $\mathcal T_{k+1,t}(e;i+1)$ in Eq.~\eqref{eq:D-in-T} drops out, while $kq=j+(k-j)/(k+1)$ gives $a=(k-j)/(k+1)$.
Using Eqs.~\eqref{eq:difference-ratio} and \eqref{eq:tail-substitution}, we have
\begin{equation}\label{eq:new-grid}
    \begin{split}
        D\Bigl(\frac{j+1}{k+1}\Bigr)
         & =\frac{j+1}{k+1}\,\mathcal T_{k,t}(e;j)+\frac{k-j}{k+1}\,\mathcal T_{k,t}(e;j+1)-\mathcal T_{k+1,t}(e;j+1) \\
         & =\frac{j+1}{(k+1)^2}\bigl[(k-j+1)d_j-(k-j)d_{j+1}\bigr]                                                    \\
         & =\frac{j+1}{(k+1)^2}\,\frac{d_{j+1}}{j+e+1}\bigl[(j+1)(k+t-j-e)-(k-j)(j+e+1)\bigr]                         \\
         & =\frac{(j+1)\,t\,d_{j+1}}{(k+1)(j+e+1)}\Bigl(\frac{j+1}{k+1}-p\Bigr).
    \end{split}
\end{equation}
Since $d_{j+1}>0$, Eq.~\eqref{eq:new-grid} shows that $D$ is nonnegative at every grid point $(j+1)/(k+1)$ in $[p,1]$.
Together with Eq.~\eqref{eq:old-grid}, $D$ is therefore nonnegative at all grid points $h/k$ and $h/(k+1)$ in $[p,1]$.

It remains to show that $D(p)\ge0$.
By Eq.~\eqref{eq:grids}, we have that $j/k\le p\le(j+1)/(k+1)$ or $(j+1)/(k+1)\le p\le(j+1)/k$ for some $0\le j\le k-1$.
In the first case, $D(p)$ lies between $D(j/k)\ge0$ and $D[(j+1)/(k+1)]\ge0$, by Eqs.~\eqref{eq:old-grid} and \eqref{eq:new-grid}.

In the second case, write $y\mathrel{:=}(j+1)/(k+1)$ and $z\mathrel{:=}(j+1)/k$ for the ends of the interval, and let $g\mathrel{:=}d_{j+1}/(j+e+1)>0$.
Equation~\eqref{eq:old-grid} at $j+1$ gives
\begin{equation}\label{eq:straddle-right}
    D(z)=\frac{(j+1)\,d_{j+1}}{k(k+1)}=(z-y)(j+e+1)g>0,
\end{equation}
and, since $y\le p$, Eq.~\eqref{eq:new-grid} gives
\begin{equation}\label{eq:straddle-left}
    D(y)=-tyg(p-y)\le0.
\end{equation}
Since $D$ is linear on $[y,z]$, we have that
\begin{equation}\label{eq:straddle}
    D(p)=D(y)+(p-y)\,\frac{D(z)-D(y)}{z-y}.
\end{equation}
By Eq.~\eqref{eq:straddle-left}, $D(p)\ge0$ if the slope $[D(z)-D(y)]/(z-y)$ is at least $tyg$.
By Eq.~\eqref{eq:straddle-left}, $D(y)\le0$, so the slope is at least $D(z)/(z-y)$, which equals $(j+e+1)g$ by Eq.~\eqref{eq:straddle-right}, and exceeds $eg=tpg\ge tyg$ because $p=e/t$ and $y\le p$.
Hence $D(q)\ge0$ for $p\le q\le1$, which proves Eq.~\eqref{eq:key-monotonicity}.
\hfill\qedsymbol

\subsection{Tightness of the exact bound}\label{sec:tightness}
\begingroup
We call an integer triple $(k,t,e)$ compatible if $k\ge k^{\mathrm L}$, $t\ge t^{\mathrm L}$, and $0\le e\le e^{\mathrm U}$, and we say that a rate $q$ is rejected for it if $\Pp[\HG(k+t,e+h,t)\le e]\le\varepsilon$ for all integers $kq{}<{}h\le k$.
Let $\phi_{1,\Z}^{\rm opt}$ be the smallest rate rejected for every compatible triple,
\begin{equation}\label{eq:qstar}
    \phi_{1,\Z}^{\rm opt}\mathrel{:=}\min\bigl\{q\in[e^{\mathrm U}/t^{\mathrm L},1):\ q\text{ is rejected for every compatible }(k,t,e)\bigr\}.
\end{equation}
\relax\space Every valid threshold is at least $\phi_{1,\Z}^{\rm opt}$.
We show that $\phi_{1,\Z}^{\rm opt}$ lies at most $1/k^{\mathrm L}$ below Eq.~\eqref{eq:intro-joint} with $\mathcal U^+=\CP^+$.
Assume $h_0<k^{\mathrm L}$, with $h_0$ given by Eq.~\eqref{eq:h0}.
Since the reference triple $(k^{\mathrm L},t^{\mathrm L},e^{\mathrm U})$ is compatible, every rate $q$ rejected for all compatible triples is also rejected at the reference triple.
Taking $h={}\lfloor k^{\mathrm L}q\rfloor+1$, Eq.~\eqref{eq:h0} then requires $\lfloor k^{\mathrm L}q\rfloor+1{}\ge h_0$, i.e., $q{}\ge{}(h_0-1)/k^{\mathrm L}$.
Moreover, $h_0$ is the numerator of Eq.~\eqref{eq:intro-joint} with $\mathcal U^+=\CP^+$, so Proposition~\ref{prop:joint-comparison} gives $\phi_{1,\Z}^{\rm opt}{}\le h_0/k^{\mathrm L}$.
Therefore,
\begin{equation}\label{eq:gap}
    \phi_{1,\Z}^{\mathrm U,\mathrm{joint}}\big|_{\mathcal U^+=\CP^+}-\frac{1}{k^{\mathrm L}}\le \phi_{1,\Z}^{\rm opt}\le\phi_{1,\Z}^{\mathrm U,\mathrm{joint}}\big|_{\mathcal U^+=\CP^+}.
\end{equation}
\endgroup

\section{Secret key length}\label{sec:key}
Section~\ref{sec:joint} establishes the joint phase-error upper bound $\phi_{1,\Z}^{\mathrm U,\mathrm{joint}}$.
Here we incorporate it, together with a lower bound on the vacuum and single-photon entropy term, into the finite-key security proof of the decoy-state BB84 protocol of Ref.~\cite[SM~II\,A]{sharp} to derive the secret key length given by Eq.~(16) of the main text.
For this, we modify only the parameter-estimation test and the security analysis of that work as follows.

Specifically, parameter estimation passes on the event
\begin{equation}\label{eq:key-test}
    \Omega_{\rm TEST}:=\bigl\{\phi_{1,\Z}^{\mathrm U,\mathrm{joint}}\le\phi_{1,\Z}^{\rm th},\ G^{\mathrm L}\ge G^{\rm th}\bigr\},
\end{equation}
for preset thresholds $\phi_{1,\Z}^{\rm th}\le1/2$ and $G^{\rm th}$, where $G^{\mathrm L}$ is a decoy-state lower bound on $n_{0,\Z}+\beta\,n_{1,\Z}$,
\begin{equation}\label{eq:key-Gth}
    n_{0,\Z}+\beta\,n_{1,\Z}\ge G^{\mathrm L},\qquad \beta:=1-h_2\!\left(\phi_{1,\Z}^{\rm th}\right),
\end{equation}
where $h_2$ is the binary entropy.
This replaces the check $n_{1,\Z}^{\mathrm L}\ge n_{1,\Z}^{\rm th}$ of Ref.~\cite[SM~II\,C]{sharp}, to which it reduces for $\beta>0$, $G^{\mathrm L}=\beta\,n_{1,\Z}^{\mathrm L}$, and $G^{\rm th}=\beta\,n_{1,\Z}^{\rm th}$.
When $\phi_{1,\Z}^{\rm th}=1/2$, we have $\beta=0$, the vacuum bits alone give the entropy bound, and we drop the phase-error conditions from all events below.

Let $\epsilon_{\rm PE}$ be the sum of the hypergeometric failure probability $\varepsilon$ and the total failure probability of the decoy-state bounds entering $\phi_{1,\Z}^{\mathrm U,\mathrm{joint}}$ and Eq.~\eqref{eq:key-Gth}, which Sec.~\ref{sec:decoy} gives for three and two intensities, and let $\epsilon_{\rm PA}$ be the privacy-amplification failure probability.
We show below that final keys of length
\begin{equation}\label{eq:key-length}
    \ell:=\left\lfloor G^{\rm th}-\lambda_{\rm EC}-\log_2\!\left(\frac{4}{3\epsilon_{\rm cor}\epsilon_{\rm PA}^2}\right)\right\rfloor
\end{equation}
are $\epsilon_{\rm cor}$-correct and $\epsilon_{\rm sec}$-secret, with
\begin{equation}\label{eq:key-secrecy}
    \epsilon_{\rm sec}=\epsilon_{\rm PA}+\epsilon_{\rm PE}
\end{equation}
when using three intensity settings (Sec.~\ref{sec:two-decoy}), and $\epsilon_{\rm sec}=\epsilon_{\rm PA}+\epsilon_{\rm PE}+\epsilon_{\rm cor}$ when using two intensity settings (Sec.~\ref{sec:one-decoy}), where the parameter-estimation procedure also uses the sifted key bit errors.

\subsection{Parameter-estimation failure bound}
By definition, the preset thresholds fail to hold for the actual counts on the event
\begin{equation}\label{eq:key-pe-fail}
    \Omega_{\rm PE}:=\bigl\{\phi_{1,\Z}>\phi_{1,\Z}^{\rm th}\bigr\}\cup\bigl\{n_{0,\Z}+\beta\,n_{1,\Z}<G^{\rm th}\bigr\},
\end{equation}
where $\phi_{1,\Z}$ is the single-photon phase-error rate.
On $\Omega_{\rm TEST}$, $\phi_{1,\Z}^{\mathrm U,\mathrm{joint}}\le\phi_{1,\Z}^{\rm th}\le1/2<1$ and $G^{\mathrm L}\ge G^{\rm th}$.
Whenever all decoy-state bounds hold, $n_{0,\Z}+\beta\,n_{1,\Z}\ge G^{\mathrm L}\ge G^{\rm th}$ excludes the second event in Eq.~\eqref{eq:key-pe-fail}, while the first requires $\phi_{1,\Z}>\phi_{1,\Z}^{\mathrm U,\mathrm{joint}}$. 
\space By Proposition~1 of the main text and Corollary~\ref{rem:rate}, the hypergeometric tail at the actual counts is then at most $\varepsilon$, so this occurs jointly with all decoy-state bounds holding with probability at most $\varepsilon$~\cite[SM Eqs.~(23)--(28)]{sharp}.
Adding the total failure probability of the decoy-state bounds yields
\begin{equation}\label{eq:key-pe}
    \Pr[\Omega_{\rm TEST},\Omega_{\rm PE}]\le\epsilon_{\rm PE}.
\end{equation}

\subsection{Secrecy proof}\label{sec:key-proof}
This section shows that keys of length~\eqref{eq:key-length} are $\epsilon_{\rm sec}$-secret.
To prove {this}, we bound the secrecy error, defined as the trace distance between the actual and ideal subnormalized states of the final key and Eve's information on acceptance~\cite[Eq.~(B9)]{trt}.
Here, acceptance means that the protocol does not abort, which occurs when both parameter estimation and error verification succeed.
For the security argument, we condition on the photon numbers $J$ of the sifted rounds and distinguish two cases~\cite{leverrier}.
If the acceptance probability is at most the probability that the test passes while the thresholds fail for the actual counts, it bounds the secrecy error.
This includes the event where $n_{0,\Z}+\beta\,n_{1,\Z}<G^{\rm th}$.
Otherwise, the entropic uncertainty relation and the leftover hash lemma bound the secrecy error by the latter probability plus $\epsilon_{\rm PA}$.
Then, averaging over $J$ gives $\epsilon_{\rm sec}$.

Let $K$ be Alice's sifted key, $K_0$ and $K_1$ its vacuum and single-photon bit strings, $J$ a classical register storing the photon numbers of the sifted rounds, $E$ Eve's system before error correction (including $J$), and $C$ the classical information revealed by Alice and Bob in error correction and verification.
We condition on $J$, which fixes $n_{0,\Z}$, $n_{1,\Z}$, and the lengths of $K_0$ and $K_1$~\cite[Remark~21]{tupkary}, and define
\begin{equation}\label{eq:key-s}
    s^2(J):=\Pr\bigl[\Omega_{\rm TEST},\Omega_{\rm PE}\mid J\bigr],
\end{equation}
whose expectation over $J$ is at most $\epsilon_{\rm PE}$ by Eq.~\eqref{eq:key-pe}.
Let $\Omega_{\rm EV}$ be the event that error verification passes.
If $n_{0,\Z}+\beta\,n_{1,\Z}<G^{\rm th}$, then $\Omega_{\rm TEST}\subseteq\Omega_{\rm PE}$, so $\Pr[\Omega_{\rm TEST},\Omega_{\rm EV}\mid J]\le s^2$.
Whenever $\Pr[\Omega_{\rm TEST},\Omega_{\rm EV}\mid J]\le s^2$, the secrecy error is at most $s^2$~\cite[Eq.~(B11)]{trt}.

Otherwise, $n_{0,\Z}+\beta\,n_{1,\Z}\ge G^{\rm th}$ and $s^2<\Pr[\Omega_{\rm TEST},\Omega_{\rm EV}\mid J]$.
The test uses the intensity-resolved detection counts and the disclosed $\X$-basis data, so its outcome can be determined before Alice measures her single-photon key registers in the $\Z$ basis. Applying the entropic uncertainty relation to the subnormalized state restricted to $\Omega_{\rm TEST}$ gives $H_{\min}^{s}(K_1|E)\ge\beta\,n_{1,\Z}$~\cite[Eq.~(B8)]{trt}, where $H_{\min}^{s}$ is the $s$-smooth min-entropy.
Since Alice's vacuum bits $K_0$ are uniform and independent of Bob's outcomes, $K_1$, and $E$, and appending $K_0$ leaves purified distances unchanged,
\begin{equation}\label{eq:key-single}
    H_{\min}^{s}(K_0K_1|E)\ge n_{0,\Z}+\beta\,n_{1,\Z}\ge G^{\rm th}.
\end{equation}
For the whole key on the accepted state restricted to $\Omega_{\rm TEST}\cap\Omega_{\rm EV}$,
\begin{equation}\label{eq:key-entropy}
    \begin{split}
        H_{\min}^{s}(K|CE) & \ge H_{\min}^{s}(K_0K_1|CE)
        \ge G^{\rm th}-\lambda_{\rm EC}-\log_2\frac{2}{\epsilon_{\rm cor}}.
    \end{split}
\end{equation}
The first inequality drops the multiphoton bits of $K$~\cite[Lemma~6.17]{tomamichelbook}. The second subtracts the error-correction and verification leakages~\cite[Lemma~6.18]{tomamichelbook} from Eq.~\eqref{eq:key-single} and restricts further to $\Omega_{\rm EV}$~\cite[Lemma~10]{leverrier}.

For privacy amplification with 2-universal hashing, the leftover hash lemma of Ref.~\cite[Eqs.~(3) and (A43)]{trt} ensures that the secrecy error is at most $s^2+\epsilon_{\rm PA}$ whenever
\begin{equation}\label{eq:key-lhl}
    2^{\,\ell+1-H_{\min}^{s}(K|CE)}\le3\,\epsilon_{\rm PA}^2.
\end{equation}
By Eq.~\eqref{eq:key-entropy}, the key length~\eqref{eq:key-length} satisfies Eq.~\eqref{eq:key-lhl}, since
\begin{equation}\label{eq:key-length-check}
    \ell+1-H_{\min}^{s}(K|CE)\le\ell+1-G^{\rm th}+\lambda_{\rm EC}+\log_2(2/\epsilon_{\rm cor})\le\log_2(3\epsilon_{\rm PA}^2).
\end{equation}
Since $J$ is classical in $E$, averaging over $J$ yields Eq.~\eqref{eq:key-secrecy}.

\subsection{Extension to two \texorpdfstring{intensity settings}{intensity settings}}\label{sec:key-two}
With two intensities, $\mu>\nu>0$ (Sec.~\ref{sec:one-decoy}), we run the protocol of Ref.~\cite[SM~II\,A]{sharp} with two changes, following Ref.~\cite[Sec.~2.1.2 and Fig.~2]{wiesemann}.
First, parameter estimation takes place after error correction and verification, and it also uses the number $\hat m_{\Z,\gamma}$ of bit errors in $\mathcal{Z}^{\rm sift}$ coming from rounds with intensity $\gamma$, which Bob computes by comparing his sifted key with his corrected key.
The second change is that only the pass/abort outcome of parameter estimation is announced.
The decoy-state bounds of Sec.~\ref{sec:one-decoy}, which use these errors to bound $n_{0,\Z}$ in Eq.~\eqref{eq:one-vac}, are expressed in terms of the actual bit-error counts $m_{\Z,\gamma}$.
Parameter estimation passes on
\begin{equation}\label{eq:key-test-two}
    \hat\Omega_{\rm TEST}:=\Omega_{\rm EV}\cap\bigl\{\phi_{1,\Z}^{\mathrm U,\mathrm{joint}}\le\phi_{1,\Z}^{\rm th},\ G^{\mathrm L}\ge G^{\rm th}\bigr\},
\end{equation}
where $\phi_{1,\Z}^{\mathrm U,\mathrm{joint}}$ and $G^{\mathrm L}$ are evaluated with $\hat m_{\Z,\gamma}$.
Since $\hat\Omega_{\rm TEST}$ now depends on key bit values, the uncertainty relation cannot be applied to the state restricted to it~\cite[Sec.~4.4.3]{wiesemann}.
Instead, we use the key-independent event for the actual counts~\cite[Table~2]{wiesemann},
\begin{equation}\label{eq:key-omega-circ}
    \Omega_\circ:=\Bigl\{\Pr\bigl[\HG\bigl(n_{1,\Z}+n_{1,\X},\,m_{1,\X}+\lceil n_{1,\Z}\phi_{1,\Z}^{\rm th}\rceil,\,n_{1,\X}\bigr)\le m_{1,\X}\bigr]\le\varepsilon,\ \ n_{0,\Z}+\beta\,n_{1,\Z}\ge G^{\rm th}\Bigr\}.
\end{equation}
That is, on $\Omega_\circ$, the rate $\phi_{1,\Z}^{\rm th}$ is rejected for the actual triple $(n_{1,\Z},n_{1,\X},m_{1,\X})$ in the sense of Sec.~\ref{sec:joint}, and $n_{0,\Z}+\beta\,n_{1,\Z}\ge G^{\rm th}$.

As in the proof of Proposition~1 of the main text~\cite[SM Eqs.~(23)--(28)]{sharp},
\begin{equation}\label{eq:key-circ-phase}
    \Pr\bigl[\Omega_\circ,\ \phi_{1,\Z}>\phi_{1,\Z}^{\rm th}\bigr]\le\varepsilon.
\end{equation}
\relax\space A correct key gives $\hat m_{\Z,\gamma}=m_{\Z,\gamma}$, so that $\hat\Omega_{\rm TEST}\subseteq\Omega_{\rm TEST}$, and valid decoy-state bounds give $\Omega_{\rm TEST}\subseteq\Omega_\circ$ by Corollary~\ref{rem:rate}~\cite[Eq.~(47)]{wiesemann}. Hence
\begin{equation}\label{eq:key-implication}
    \bigl(\text{all decoy-state bounds hold},\ \text{corrected key}=\text{Alice's sifted key}\bigr)\ \Longrightarrow\ \hat\Omega_{\rm TEST}\subseteq\Omega_\circ.
\end{equation}
If the decoy-state bounds meet the thresholds but the actual counts do not, then either a decoy-state bound fails or error verification passes with an incorrect key.
Since the decoy-state bounds fail with probability at most $\epsilon_{\rm PE}-\varepsilon$ and error verification passes with an incorrect key with probability at most $\epsilon_{\rm cor}$~\cite[Eqs.~(31) and (35)]{wiesemann},
\begin{equation}\label{eq:key-pe-two}
    \Pr\bigl[\hat\Omega_{\rm TEST}{}\cap\Omega_\circ^{\rm c}\bigr]\le\epsilon_{\rm PE}-\varepsilon+\epsilon_{\rm cor}.
\end{equation}

Conditioned on $J$, we split the accepted state restricted to $\hat\Omega_{\rm TEST}$ into $\hat\Omega_{\rm TEST}\cap\Omega_\circ$ and $\hat\Omega_{\rm TEST}{}\cap\Omega_\circ^{\rm c}$~\cite[Eqs.~(25) and (35)]{wiesemann}.
On $\hat\Omega_{\rm TEST}{}\cap\Omega_\circ^{\rm c}$, the secrecy error is at most $\Pr[\hat\Omega_{\rm TEST}{}\cap\Omega_\circ^{\rm c}\mid J]$~\cite[Eq.~(B11)]{trt}.
On $\hat\Omega_{\rm TEST}\cap\Omega_\circ$, repeating Sec.~\ref{sec:key-proof} with $\Omega_\circ$ in place of $\Omega_{\rm TEST}$, $\hat\Omega_{\rm TEST}\cap\Omega_\circ$ in place of $\Omega_{\rm TEST}\cap\Omega_{\rm EV}$, and $r$ in place of $s$, where $r^2(J):=\Pr[\Omega_\circ,\phi_{1,\Z}>\phi_{1,\Z}^{\rm th}\mid J]$, bounds the secrecy error by $r^2(J){}+\epsilon_{\rm PA}$~\cite[Eqs.~(51)--(53) and Lemma~1]{wiesemann}.
Averaging both contributions over $J$ with Eqs.~\eqref{eq:key-circ-phase} and~\eqref{eq:key-pe-two} shows that keys of length~\eqref{eq:key-length} are $\epsilon_{\rm cor}$-correct and $\epsilon_{\rm sec}$-secret with
\begin{equation}\label{eq:key-secrecy-two}
    \epsilon_{\rm sec}=\epsilon_{\rm PA}+\epsilon_{\rm PE}+\epsilon_{\rm cor}.
\end{equation}

\subsection{Comparison with the previous key length}
Compared with Ref.~\cite[SM~II\,A]{sharp}, the analysis above makes two improvements. First, replacing the leftover hash lemma of Ref.~\cite{tssr} with that of Ref.~\cite{trt} reduces the smoothing penalty from $2s$~\cite[Eq.~(4)]{trt} to $s^2$~\cite[Eqs.~(2) and (A43)]{trt}. Second, Eq.~\eqref{eq:key-single} removes the slack $\delta$ introduced by the smooth min-entropy chain rule~\cite{vitanov,passive}.
Together, they reduce $\epsilon_{\rm sec}$ from $2(\sqrt{\epsilon_{\rm PE}}+\delta)+\epsilon_{\rm PA}$ to $\epsilon_{\rm PE}+\epsilon_{\rm PA}$ (or $\epsilon_{\rm PE}+\epsilon_{\rm PA}+\epsilon_{\rm cor}$ for the case of two intensity settings) and eliminate $\delta$ from the key length.
In Fig.~1 of the main text and Fig.~\ref{fig:all-curves}, we set $\epsilon_{\rm PE}=\epsilon_{\rm PA}=\epsilon_{\rm cor}=10^{-8}$, giving $\epsilon_{\rm sec}=2\times10^{-8}$ for three intensity settings. Under the secrecy bound of Ref.~\cite{sharp}, the same $\epsilon_{\rm sec}$ and $\epsilon_{\rm PA}$ would require $2(\sqrt{\epsilon_{\rm PE}}+\delta)=10^{-8}$, which implies $\epsilon_{\rm PE}<2.5\times10^{-17}$.
All key rates in the main text and in this document, including those based on the phase-error and decoy-state bounds of Ref.~\cite{sharp}, use Eq.~\eqref{eq:key-length} so that comparisons isolate the statistical bounds.

\section{Decoy-state analysis}\label{sec:decoy}
\subsection{Three \texorpdfstring{intensity settings}{intensity settings}}\label{sec:two-decoy}
We adopt the decoy-state BB84 protocol~\cite[SM~II\,A]{sharp}, the confidence bounds $B^{\pm}$~\cite[SM~II\,B\,1--II\,B\,4]{sharp}, where $B^{\pm}(\varepsilon,n,N)$ are upper and lower confidence limits, each failing with probability at most $\varepsilon$, on the mean of a sum of $N$ independent Bernoulli trials with $n$ observed successes, and the failure-probability framework~\cite[SM~II\,C]{sharp}.
Here, we derive tight analytical decoy-state bounds for any three intensities $\mu>\nu>\omega\ge0$, selected with probabilities $p_\gamma>0$, assuming a common failure probability $\varepsilon$ per one-sided statistical bound.

Let $n_{\Xe,\gamma}$ be the number of sifted key detections with intensity $\gamma$, of total size $N_\Xe=\sum_\gamma n_{\Xe,\gamma}$, and let $n_{j,\Xe}$ be the number of $j$-photon sifted key detections, so that $\sum_{j\ge0}n_{j,\Xe}=N_\Xe$.
Under the counterfactual argument of Ref.~\cite{lim}, where the intensities are assigned only after detection, a $j$-photon count receives intensity $\gamma$ with probability $p_{\gamma|j}\mathrel{:=}\mathrm e^{-\gamma}\gamma^jp_\gamma/(j!\,\tau_j)$, where $\tau_j\mathrel{:=}\sum_\gamma \mathrm e^{-\gamma}\gamma^jp_\gamma/j!$.
Conditioned on the photon numbers, $n_{\Xe,\gamma}$ has mean
\begin{equation}\label{eq:decoy-mean}
    n_{\Xe,\gamma}^{*}=\sum_{j\ge0}p_{\gamma|j}\,n_{j,\Xe},
    \qquad\text{or}\qquad
    \frac{\mathrm e^{\gamma}}{p_\gamma}n_{\Xe,\gamma}^{*}=\sum_{j\ge0}\frac{\gamma^j}{j!}\frac{n_{j,\Xe}}{\tau_j},
\end{equation}
with $\sum_\gamma n_{\Xe,\gamma}^{*}=N_\Xe$.
For $n_{\Xe,\gamma}^{\pm}\mathrel{:=}B^{\pm}(\varepsilon,n_{\Xe,\gamma},N_\Xe)$, the confidence bounds satisfy
\begin{equation}\label{eq:decoy-ci}
    n_{\Xe,\gamma}^{-}\overset{\varepsilon}{\le} n_{\Xe,\gamma}^{*}\overset{\varepsilon}{\le} n_{\Xe,\gamma}^{+},
\end{equation}
where the superscript over an inequality symbol indicates the maximum probability with which the inequality fails.

\subsubsection{Lower bound on the single-photon counts}
Subtracting Eq.~\eqref{eq:decoy-mean} at $\omega$ from Eq.~\eqref{eq:decoy-mean} at $\gamma\in\{\mu,\nu\}$ eliminates the vacuum ($j=0$) term,
\begin{equation}\label{eq:decoy-k-omega}
    \frac{\mathrm e^{\gamma}}{p_\gamma}n_{\Xe,\gamma}^{*}-\frac{\mathrm e^{\omega}}{p_\omega}n_{\Xe,\omega}^{*}
    =(\gamma-\omega)\frac{n_{1,\Xe}}{\tau_1}+(\gamma^2-\omega^2)\frac{n_{2,\Xe}}{2\tau_2}+\sum_{j\ge3}(\gamma^j-\omega^j)\frac{n_{j,\Xe}}{j!\,\tau_j}.
\end{equation}
Taking $(\mu^2-\omega^2)$ times Eq.~\eqref{eq:decoy-k-omega} at $\gamma=\nu$ minus $(\nu^2-\omega^2)$ times Eq.~\eqref{eq:decoy-k-omega} at $\gamma=\mu$ then eliminates the two-photon ($j=2$) term:
\begin{equation}\label{eq:decoy-no-two}
    \begin{split}
         & (\mu^2-\omega^2)\frac{\mathrm e^{\nu}}{p_\nu}n_{\Xe,\nu}^{*}-(\mu^2-\nu^2)\frac{\mathrm e^{\omega}}{p_\omega}n_{\Xe,\omega}^{*}-(\nu^2-\omega^2)\frac{\mathrm e^{\mu}}{p_\mu}n_{\Xe,\mu}^{*} \\
         & \qquad=(\mu-\nu)(\nu-\omega)(\mu-\omega)\frac{n_{1,\Xe}}{\tau_1}+\sum_{j\ge3}\left[(\mu^2-\omega^2)(\nu^j-\omega^j)-(\nu^2-\omega^2)(\mu^j-\omega^j)\right]\frac{n_{j,\Xe}}{j!\,\tau_j}.
    \end{split}
\end{equation}
For $j\ge3$, convexity of $u\mapsto u^{j/2}$ on $[0,\infty)$ implies $(\nu^j-\omega^j)/(\nu^2-\omega^2)\le(\mu^j-\omega^j)/(\mu^2-\omega^2)$, so each bracketed coefficient in Eq.~\eqref{eq:decoy-no-two} is nonpositive.
Dropping the $j\ge3$ sum and dividing by $(\mu-\nu)(\nu-\omega)(\mu-\omega)/\tau_1$ yields~\cite{chau}
\begin{equation}\label{eq:decoy-three}
    n_{1,\Xe}\ge a_\nu n_{\Xe,\nu}^{*}-a_\omega n_{\Xe,\omega}^{*}-a_\mu n_{\Xe,\mu}^{*},
\end{equation}
where
\begin{equation}\label{eq:decoy-a}
    a_\gamma:=\frac{\tau_1\mathrm e^{\gamma}}{p_\gamma}\,\frac{\gamma'^2-\gamma''^2}{(\mu-\nu)(\nu-\omega)(\mu-\omega)}.
\end{equation}
Here, $\gamma\in\{\mu,\nu,\omega\}$, and $\gamma'>\gamma''$ are the other two intensities.
Bounding all three means in Eq.~\eqref{eq:decoy-three} directly requires three statistical estimates, as does Ref.~\cite[SM Eq.~(9)]{sharp}.
Instead, using $\sum_\gamma n_{\Xe,\gamma}^{*}=N_\Xe$~\cite{xu} to eliminate $n_{\Xe,\mu}^{*}$ when $a_\omega\ge a_\mu$, and $n_{\Xe,\omega}^{*}$ when $a_\omega<a_\mu$, leaves only two means to bound.
By the union bound~\cite{bonferroni}, this gives
\begin{equation}\label{eq:decoy-key}
    n_{1,\Xe}\overset{2\varepsilon}{\ge}n_{1,\Xe}^{\mathrm L}:=
    \begin{cases}
        (a_\nu+a_\mu)\,n_{\Xe,\nu}^{-}-(a_\omega-a_\mu)\,n_{\Xe,\omega}^{+}-a_\mu N_\Xe,    & a_\omega\ge a_\mu, \\
        (a_\nu+a_\omega)\,n_{\Xe,\nu}^{-}-(a_\mu-a_\omega)\,n_{\Xe,\mu}^{+}-a_\omega N_\Xe, & a_\omega<a_\mu.
    \end{cases}
\end{equation}

\subsubsection{Upper bound on the single-photon test errors}
Let $m_{\X,\gamma}$ be the number of bit errors with intensity $\gamma$ in the test data $\mathcal{X}^{\rm test}$~\cite[SM~II\,A]{sharp}, with total $M_\X=\sum_\gamma m_{\X,\gamma}$, and let $m_{j,\X}$ be the number of $j$-photon bit errors, so that $\sum_{j\ge0}m_{j,\X}=M_\X$.
As in Eqs.~\eqref{eq:decoy-mean} and~\eqref{eq:decoy-ci}, the conditional means satisfy
\begin{equation}\label{eq:decoy-mean-errors}
    m_{\X,\gamma}^{*}=\sum_{j\ge0}p_{\gamma|j}\,m_{j,\X},
    \qquad\text{or}\qquad
    \frac{\mathrm e^{\gamma}}{p_\gamma}m_{\X,\gamma}^{*}=\sum_{j\ge0}\frac{\gamma^j}{j!}\frac{m_{j,\X}}{\tau_j},
\end{equation}
and, for $m_{\X,\gamma}^{\pm}\mathrel{:=}B^{\pm}(\varepsilon,m_{\X,\gamma},M_\X)$,
\begin{equation}\label{eq:decoy-ci-errors}
    m_{\X,\gamma}^{-}\overset{\varepsilon}{\le} m_{\X,\gamma}^{*}\overset{\varepsilon}{\le} m_{\X,\gamma}^{+}.
\end{equation}

Subtracting Eq.~\eqref{eq:decoy-mean-errors} at $\omega$ from that at $\nu$ eliminates the vacuum term $m_{0,\X}$. Dropping the nonnegative $j\ge2$ sum then gives the bound of Ref.~\cite{lim},
\begin{equation}\label{eq:decoy-e1}
    m_{1,\X}\overset{2\varepsilon}{\le}\frac{\tau_1}{\nu-\omega}\left(\frac{\mathrm e^{\nu}}{p_\nu}m_{\X,\nu}^{+}-\frac{\mathrm e^{\omega}}{p_\omega}m_{\X,\omega}^{-}\right).
\end{equation}
Using only the observed total $M_\X$ and the same two confidence limits $m_{\X,\nu}^{+}$ and $m_{\X,\omega}^{-}$, we obtain two additional single-intensity bounds at no extra failure-probability cost.

Retaining only the $j=1$ term in Eq.~\eqref{eq:decoy-mean-errors} at $\gamma=\nu$ gives $m_{\X,\nu}^{*}\ge p_{\nu|1}\,m_{1,\X}$, so
\begin{equation}\label{eq:decoy-nu-only}
    m_{1,\X}\overset{\varepsilon}{\le}\frac{m_{\X,\nu}^{+}}{p_{\nu|1}}.
\end{equation}

Since $\omega$ is the smallest intensity, $p_{\omega|j}<p_{\omega|0}$ for all $j\ge1$.
Bounding $p_{\omega|j}\le p_{\omega|0}$ for all $j\ne1$ in Eq.~\eqref{eq:decoy-mean-errors} at $\gamma=\omega$ yields $m_{\X,\omega}^{*}\le p_{\omega|1}\,m_{1,\X}+p_{\omega|0}\,(M_\X-m_{1,\X})$, hence
\begin{equation}\label{eq:decoy-omega-upper}
    m_{1,\X}\overset{\varepsilon}{\le}\mbox{}\frac{p_{\omega|0}\,M_\X-m_{\X,\omega}^{-}}{p_{\omega|0}-p_{\omega|1}}.
\end{equation}

Since Eqs.~\eqref{eq:decoy-e1}--\eqref{eq:decoy-omega-upper} and $m_{1,\X}\le M_\X$ all hold simultaneously whenever $m_{\X,\nu}^{*}\le m_{\X,\nu}^{+}$ and $m_{\X,\omega}^{*}\ge m_{\X,\omega}^{-}$, taking their minimum gives
\begin{equation}\label{eq:decoy-error}
    m_{1,\X}\overset{2\varepsilon}{\le}m_{1,\X}^{\mathrm U}:=\bigg\lfloor\min\left\{M_\X,\ \frac{m_{\X,\nu}^{+}}{p_{\nu|1}},\ \mbox{}\frac{p_{\omega|0}\,M_\X-m_{\X,\omega}^{-}}{p_{\omega|0}-p_{\omega|1}},\ \frac{\tau_1}{\nu-\omega}\left(\frac{\mathrm e^{\nu}}{p_\nu}m_{\X,\nu}^{+}-\frac{\mathrm e^{\omega}}{p_\omega}m_{\X,\omega}^{-}\right)\right\}\bigg\rfloor.
\end{equation}
The floor applies because $m_{1,\X}$ is an integer.
    The last entry is Eq.~\eqref{eq:decoy-e1}, which uses the same two limits, so Eq.~\eqref{eq:decoy-error} is never looser than the bound of Refs.~\cite{lim,sharp}.
\par
    \subsubsection{Upper bound on the phase-error rate}
    Equations~\eqref{eq:decoy-mean} and~\eqref{eq:decoy-ci} hold in the same way for the counts $n_{\X,\gamma}$ in $\mathcal{X}^{\rm test}$, of total $N_\X$.
    The single-photon and vacuum detections in $\mathcal{X}^{\rm test}$ share the $M_\X$ test errors: the more of these errors come from single photons, the fewer vacuum detections the data allow, and the larger the single-photon test count $n_{1,\X}$ must be.
    Below, we turn this coupling into a lower bound $n_{1,\X}\overset{2\varepsilon}{\ge}\mathcal{N}_{1,\X}(m_{1,\X})$ that increases with $m_{1,\X}$, and then deduce a closed-form upper bound $m_{1,\X}/n_{1,\X}\le e'/\mathcal{N}_{1,\X}(0)$ to apply Corollary~\ref{rem:rate}.

    \textit{Vacuum test count.}---A vacuum pulse carries no information about Alice's bit, so each vacuum test detection is an error with probability $1/2$, independently of the others. Given $n_{0,\X}$, the number of vacuum test errors therefore satisfies $m_{0,\X}\sim\mathrm{Bin}(n_{0,\X},1/2)$.
    For an integer $m\ge0$, let
    \begin{equation}\label{eq:decoy-V}
        \mathcal{V}^{\rm ex}_\varepsilon(m):=\max\Big\{r\in\mathbb Z_{\ge m}:\ \Pr\big[\mathrm{Bin}(r,1/2)\le m\big]>\varepsilon\Big\}
    \end{equation}
    be the largest integer number of trials $r$ for which observing at most $m$ errors has probability greater than $\varepsilon$.
    Since $\Pr[\mathrm{Bin}(r,1/2)\le m]$ decreases with $r$, $n_{0,\X}>\mathcal{V}^{\rm ex}_\varepsilon(m_{0,\X})$ implies $\Pr[\mathrm{Bin}(n_{0,\X},1/2)\le m_{0,\X}]\le\varepsilon$, so $n_{0,\X}\overset{\varepsilon}{\le}\mathcal{V}^{\rm ex}_\varepsilon(m_{0,\X})$. Since the tail increases with $m$, $\mathcal{V}^{\rm ex}_\varepsilon$ is nondecreasing.
    To obtain a closed-form increment bound below, we relax $\mathcal{V}^{\rm ex}_\varepsilon$ via Hoeffding's inequality~\cite[Thm.~1, Eq.~(2.3)]{hoeffding}, $\Pr[\mathrm{Bin}(r,1/2)\le m]\le\exp[-(r-2m)^2/(2r)]$ for $r\ge2m$, giving
    \begin{equation}\label{eq:decoy-Vbar}
        \mathcal{V}^{\rm ex}_\varepsilon(m)\le\mathcal{V}_\varepsilon(m):=2m+\ln\frac1\varepsilon+\sqrt{4m\ln\frac1\varepsilon+\ln^2\frac1\varepsilon},
    \end{equation}
    whose increments satisfy $\mathcal{V}_\varepsilon(m+1)-\mathcal{V}_\varepsilon(m)\le4$.
    With $m_{0,\X}\le M_\X-m_{1,\X}$ and $n_{0,\X}\le N_\X-n_{1,\X}\le N_\X-m_{1,\X}$, the vacuum count satisfies
    \begin{equation}\label{eq:decoy-e-v}
        n_{0,\X}\overset{\varepsilon}{\le}\mathcal{N}_{0,\X}(m_{1,\X}),\qquad\mathcal{N}_{0,\X}(m):=\min\Big\{N_\X-m,\ \mathcal{V}_\varepsilon(M_\X-m)\Big\}.
    \end{equation}

    \textit{Coupled single-photon test count.}---Since $\mu$ is the largest intensity, $p_{\mu|j}\ge p_{\mu|2}$ for all $j\ge2$, so Eq.~\eqref{eq:decoy-mean} in $\mathcal{X}^{\rm test}$ at $\gamma=\mu$ gives $n_{\X,\mu}^{*}\ge p_{\mu|0}\,n_{0,\X}+p_{\mu|1}\,n_{1,\X}+p_{\mu|2}(N_\X-n_{0,\X}-n_{1,\X})$.
    Since $p_{\mu|0}<p_{\mu|1}<p_{\mu|2}$, solving for $n_{1,\X}$ with the upper limit $n_{\X,\mu}^{+}$, Eq.~\eqref{eq:decoy-e-v}, and $n_{1,\X}\ge m_{1,\X}$ gives
    \begin{equation}\label{eq:decoy-t-coupled}
        n_{1,\X}\overset{2\varepsilon}{\ge}\mathcal{N}_{1,\X}(m_{1,\X}),\qquad\mathcal{N}_{1,\X}(m):=\max\left\{m,\ \left\lceil\frac{p_{\mu|2}N_\X-n_{\X,\mu}^{+}}{p_{\mu|2}-p_{\mu|1}}-\frac{p_{\mu|2}-p_{\mu|0}}{p_{\mu|2}-p_{\mu|1}}\,\mathcal{N}_{0,\X}(m)\right\rceil\right\}.
    \end{equation}
    Because $\mathcal{N}_{0,\X}(m-1)-\mathcal{N}_{0,\X}(m)\le4$ by Eqs.~\eqref{eq:decoy-Vbar} and~\eqref{eq:decoy-e-v}, and $\lceil x\rceil-\lceil x-y\rceil\le\lceil y\rceil$, $\mathcal{N}_{1,\X}$ is nondecreasing with increments bounded for every integer $1\le m\le M_\X$ by
    \begin{equation}\label{eq:decoy-sigma}
        \mathcal{N}_{1,\X}(m)-\mathcal{N}_{1,\X}(m-1)\le\sigma:=\left\lceil4\,\frac{p_{\mu|2}-p_{\mu|0}}{p_{\mu|2}-p_{\mu|1}}\right\rceil.
    \end{equation}

    \textit{Closed-form ratio and phase-error bound.}---By Eqs.~\eqref{eq:decoy-error} and~\eqref{eq:decoy-t-coupled}, $n_{1,\X}\overset{2\varepsilon}{\ge}\mathcal{N}_{1,\X}(m_{1,\X})\ge\mathcal{N}_{1,\X}(0)$ and $0\le m_{1,\X}\overset{2\varepsilon}{\le}m_{1,\X}^{\mathrm U}$.
    Writing $u:=\mathcal{N}_{1,\X}(m_{1,\X})$ and summing Eq.~\eqref{eq:decoy-sigma} from $m_{1,\X}+1$ to $m_{1,\X}^{\mathrm U}$ gives, for $0\le m_{1,\X}\le m_{1,\X}^{\mathrm U}$,
    \begin{equation}\label{eq:decoy-t-slope}
        \mathcal{N}_{1,\X}(0)\le u\le\mathcal{N}_{1,\X}(m_{1,\X}^{\mathrm U}),
        \qquad
        m_{1,\X}\le m_{1,\X}^{\mathrm U}-\frac{\mathcal{N}_{1,\X}(m_{1,\X}^{\mathrm U})-u}{\sigma}.
    \end{equation}
    For $\mathcal{N}_{1,\X}(0)\ge1$, dividing by $n_{1,\X}\ge u$ yields
    \begin{equation}\label{eq:decoy-e-ref}
        \frac{m_{1,\X}}{n_{1,\X}}\le\frac{m_{1,\X}}{u}
        \le\frac{m_{1,\X}^{\mathrm U}-\mathcal{N}_{1,\X}(m_{1,\X}^{\mathrm U})/\sigma}{u}+\frac1\sigma
        \le\frac{e'}{\mathcal{N}_{1,\X}(0)},
    \end{equation}
    where the last inequality follows because the middle expression is monotone in $u\in[\mathcal{N}_{1,\X}(0),\,\mathcal{N}_{1,\X}(m_{1,\X}^{\mathrm U})]$, so its maximum is attained at one of the two endpoints, giving
    \begin{equation}\label{eq:decoy-eprime}
        e':=\left\lceil\max\left\{m_{1,\X}^{\mathrm U}-\frac{\mathcal{N}_{1,\X}(m_{1,\X}^{\mathrm U})-\mathcal{N}_{1,\X}(0)}{\sigma},\ \frac{\mathcal{N}_{1,\X}(0)\,m_{1,\X}^{\mathrm U}}{\mathcal{N}_{1,\X}(m_{1,\X}^{\mathrm U})}\right\}\right\rceil.
    \end{equation}
    Together with $n_{1,\Z}\overset{2\varepsilon}{\ge}\lceil n_{1,\Z}^{\mathrm L}\rceil$ from Eq.~\eqref{eq:decoy-key}, Corollary~\ref{rem:rate} applies with $(n_{1,\Z},n_{1,\X},m_{1,\X})$ in place of $(k,t,e)$ and $(\lceil n_{1,\Z}^{\mathrm L}\rceil,\mathcal{N}_{1,\X}(0),e')$ in place of $(k^{\mathrm L},t^{\mathrm L},e^{\mathrm U})$, giving the joint phase-error upper bound
    \begin{equation}\label{eq:decoy-phi-coupled}
        \phi_{1,\Z}^{\mathrm U,\mathrm{joint}}:=\frac{1}{\lceil n_{1,\Z}^{\mathrm L}\rceil}\left\lceil\big(\lceil n_{1,\Z}^{\mathrm L}\rceil+\mathcal{N}_{1,\X}(0)\big)\,\mathcal U^+_{\lceil n_{1,\Z}^{\mathrm L}\rceil+\mathcal{N}_{1,\X}(0),\,\mathcal{N}_{1,\X}(0),\,\varepsilon}\big(e'/\mathcal{N}_{1,\X}(0)\big)-e'\right\rceil.
    \end{equation}
    We set $\phi_{1,\Z}^{\mathrm U,\mathrm{joint}}=1$ if $\lceil n_{1,\Z}^{\mathrm L}\rceil<1$, $m_{1,\X}^{\mathrm U}<0$, $\mathcal{N}_{1,\X}(0)=0$, or $\mathcal{N}_{1,\X}(0)\le e'$.
    For $\phi_{1,\Z}^{\rm th}=1/2$, $\beta=0$ and parameter estimation drops the phase-error check.

\par

\par
    \subsubsection{Lower bound on the entropy term}
    The key length of Eq.~\eqref{eq:key-length} uses a lower bound $G^{\mathrm L}$ on $n_{0,\Z}+\beta\,n_{1,\Z}$, with $\beta$ as in Eq.~\eqref{eq:key-Gth}.
    The vacuum counts satisfy~\cite[Eq.~(2)]{lim}
    \begin{equation}\label{eq:decoy-vac-lim}
        n_{0,\Z}\ge b_\omega\,n_{\Z,\omega}^{*}-b_\nu\,n_{\Z,\nu}^{*},
        \qquad
        b_\omega\mathrel{:=}\frac{\tau_0\,\nu\,\mathrm e^{\omega}}{(\nu-\omega)\,p_\omega},
        \quad
        b_\nu\mathrel{:=}\frac{\tau_0\,\omega\,\mathrm e^{\nu}}{(\nu-\omega)\,p_\nu}.
    \end{equation}
    Bounding the vacuum and single-photon terms of Eq.~\eqref{eq:key-Gth} separately, with Eq.~\eqref{eq:decoy-vac-lim} and $n_{1,\Z}^{\mathrm L}$ of Eq.~\eqref{eq:decoy-key}, gives
    \begin{equation}\label{eq:decoy-G-separate}
        n_{0,\Z}+\beta\,n_{1,\Z}\overset{4\varepsilon}{\ge}\text{}\max\left\{0,\ b_\omega\,n_{\Z,\omega}^{-}-b_\nu\,n_{\Z,\nu}^{+}\right\}{}+\beta\,n_{1,\Z}^{\mathrm L}.
    \end{equation}
    Here $n_{1,\Z}^{\mathrm L}$ takes $n_{\Z,\nu}^{-}$, while the vacuum term takes $n_{\Z,\nu}^{+}$, so the two terms use opposite worst cases for the same mean, and likewise for $n_{\Z,\omega}^{*}$ when $a_\omega\ge a_\mu$.
    A joint bound avoids this by adding the two inequalities before replacing any mean by a confidence limit.
    Since $n_{0,\Z}\ge0$, Eq.~\eqref{eq:decoy-vac-lim} also holds multiplied by any $\lambda\in[0,1]$. We take
    \begin{equation}\label{eq:decoy-lambda}
        \lambda:=\min\left\{1,\ \frac{\beta\,(a_\nu+\min\{a_\mu,a_\omega\})}{b_\nu}\right\},
    \end{equation}
    with $\lambda:=1$ for $\omega=0$, where $b_\nu=0$.
    Adding $\lambda$ times Eq.~\eqref{eq:decoy-vac-lim} to $\beta$ times Eq.~\eqref{eq:decoy-three}, with $n_{\Z,\mu}^{*}$ or $n_{\Z,\omega}^{*}$ eliminated as in Eq.~\eqref{eq:decoy-key}, gives
    \begin{equation}\label{eq:decoy-joint-means}
        n_{0,\Z}+\beta\,n_{1,\Z}\ge
        \begin{cases}
            \beta\left[(a_\nu+a_\mu)\,n_{\Z,\nu}^{*}-(a_\omega-a_\mu)\,n_{\Z,\omega}^{*}-a_\mu N_\Z\right]+\lambda\big(b_\omega\,n_{\Z,\omega}^{*}-b_\nu\,n_{\Z,\nu}^{*}\big),    & a_\omega\ge a_\mu, \\
            \beta\left[(a_\nu+a_\omega)\,n_{\Z,\nu}^{*}-(a_\mu-a_\omega)\,n_{\Z,\mu}^{*}-a_\omega N_\Z\right]+\lambda\big(b_\omega\,n_{\Z,\omega}^{*}-b_\nu\,n_{\Z,\nu}^{*}\big), & a_\omega<a_\mu.
        \end{cases}
    \end{equation}
    Each mean is replaced by the confidence limit of Eq.~\eqref{eq:decoy-ci} that matches the sign of its total coefficient.
    The total coefficient of $n_{\Z,\nu}^{*}$ is either $\beta(a_\nu+a_\mu)-\lambda b_\nu$ or $\beta(a_\nu+a_\omega)-\lambda b_\nu$, both of which are nonnegative by Eq.~\eqref{eq:decoy-lambda}.
    That of $n_{\Z,\omega}^{*}$ is either $\lambda b_\omega-\beta(a_\omega-a_\mu)$ or $\lambda b_\omega$.
    Since $n_{0,\Z}\ge0$ also gives $n_{0,\Z}+\beta\,n_{1,\Z}\overset{2\varepsilon}{\ge}\beta\,n_{1,\Z}^{\mathrm L}$, the larger of the two lower bounds is
    \begin{equation}\label{eq:decoy-G}
        G^{\mathrm L}:=\max\left\{\beta\,n_{1,\Z}^{\mathrm L},\
        \begin{array}{ll}
            \beta\left[(a_\nu+a_\mu)\,n_{\Z,\nu}^{-}-(a_\omega-a_\mu)\,n_{\Z,\omega}^{\mp}-a_\mu N_\Z\right]+\lambda\big(b_\omega\,n_{\Z,\omega}^{\mp}-b_\nu\,n_{\Z,\nu}^{-}\big), & a_\omega\ge a_\mu, \\
            \beta\left[(a_\nu+a_\omega)\,n_{\Z,\nu}^{-}-(a_\mu-a_\omega)\,n_{\Z,\mu}^{+}-a_\omega N_\Z\right]+\lambda\big(b_\omega\,n_{\Z,\omega}^{-}-b_\nu\,n_{\Z,\nu}^{-}\big),  & a_\omega<a_\mu
        \end{array}\right\},
    \end{equation}
    where $n_{\Z,\omega}^{\mp}$ is $n_{\Z,\omega}^{-}$ for $\lambda b_\omega\ge\beta(a_\omega-a_\mu)$ and $n_{\Z,\omega}^{+}$ otherwise.
    In both cases, with $\kappa\mathrel{:=}\min\{\lambda b_\omega,\,\beta\max\{0,\,a_\omega-a_\mu\}\}$, we obtain
    \begin{equation}\label{eq:decoy-G-kappa}
        n_{0,\Z}+\beta\,n_{1,\Z}\overset{3\varepsilon}{\ge}G^{\mathrm L}=\beta\,n_{1,\Z}^{\mathrm L}+\max\left\{0,\ \lambda\big(b_\omega\,n_{\Z,\omega}^{-}-b_\nu\,n_{\Z,\nu}^{-}\big)+\kappa\,(n_{\Z,\omega}^{+}-n_{\Z,\omega}^{-})\right\}.
    \end{equation}
\par

\par
    \subsubsection{Key length}
    The simulations set $\phi_{1,\Z}^{\rm th}$ to the minimum of Eq.~\eqref{eq:decoy-phi-coupled} and $1/2$, so $\beta=1-h_2(\phi_{1,\Z}^{\rm th})$, and $G^{\rm th}=G^{\mathrm L}$ of Eq.~\eqref{eq:decoy-G} at this $\beta$. The key length is given by Eq.~\eqref{eq:key-length}.
\par

\begin{figure}[t]
    \centering
    \includegraphics[width=0.5\columnwidth]{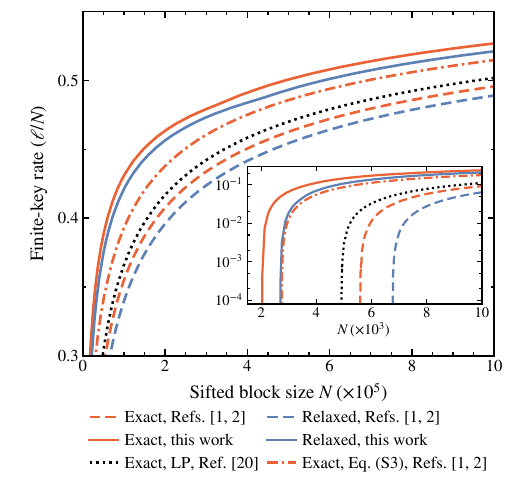}
    \caption{Finite-key rate $\ell/N$ versus sifted block size $N$, as in Fig.~1 of the main text, with the curves for both confidence bounds.
    ``Exact'' curves (red, and the dotted black curve) use the Clopper--Pearson bound $\mathcal{U}^+=\CP^+$~\cite[Eq.~(9)]{sharp} and the Poisson-binomial bounds of Bancal and Sekatski~\cite{bancal},~\cite[SM Eq.~(18)]{sharp} for the decoy-state estimates, and ``relaxed'' (blue) curves use the relaxed Chernoff bounds $\mathcal{U}^+=\Gamma^+$~\cite[Eq.~(3)]{sharp} and~\cite[SM Eq.~(13)]{sharp}.
    All curves use the key length of Eq.~\eqref{eq:key-length}.
    The dashed curves (the standard analysis, labeled ``Refs.~[1,~2]'') use the standard phase-error bound of Eq.~\eqref{eq:published-bound} with the decoy-state bounds of Ref.~\cite[Eqs.~(2)--(4)]{lim}, applied to both the counts and the test errors, and $\varepsilon=\epsilon_{\rm PE}/16$, and the solid curves (this work) use the phase-error bound of Eq.~\eqref{eq:decoy-phi-coupled} with the bounds of Eqs.~\eqref{eq:decoy-key}, \eqref{eq:decoy-error}, \eqref{eq:decoy-t-coupled}, \eqref{eq:decoy-eprime}, and~\eqref{eq:decoy-G} and $\varepsilon=\epsilon_{\rm PE}/8$.
    The dash-dotted curve (our phase-error bound alone) uses Eq.~\eqref{eq:intro-joint} with the decoy-state bounds of the dashed curves and $\varepsilon=\epsilon_{\rm PE}/13$.
    The dotted black curve (the LP analysis) uses Eq.~\eqref{eq:published-bound} with the LPs of Ref.~\cite{geo} and $\varepsilon=\epsilon_{\rm PE}/21$.
    All curves share the physical inputs of Fig.~1 of the main text and $\epsilon_{\rm PE}=\epsilon_{\rm PA}=\epsilon_{\rm cor}=10^{-8}$, and the dashed and dash-dotted curves include the vacuum term of Ref.~\cite{lim}. The intensities, their probabilities, and the basis probability are optimized separately for each curve.
    The inset shows the small-block-size regime.}
    \label{fig:all-curves}
\end{figure}

The three-intensity analysis uses eight one-sided statistical bounds.
    Three are the limits $n_{\Z,\nu}^{-}$ and $n_{\Z,\omega}^{+}$ (or $n_{\Z,\mu}^{+}$) of $n_{1,\Z}^{\mathrm L}$ and the limit $n_{\Z,\omega}^{-}$ of Eq.~\eqref{eq:decoy-G}.
    Two are the limit $n_{\X,\mu}^{+}$ of Eq.~\eqref{eq:decoy-t-coupled} and the bound of Eq.~\eqref{eq:decoy-e-v}.
    Two are the limits $m_{\X,\nu}^{+}$ and $m_{\X,\omega}^{-}$ of $m_{1,\X}^{\mathrm U}$.
    The eighth is the phase-error bound of Eq.~\eqref{eq:decoy-phi-coupled}.
    The total failure probability of the decoy-state and phase-error bounds is therefore $8\varepsilon$, so $\varepsilon=\epsilon_{\rm PE}/8$.
    The curves of this work in Fig.~1 of the main text and in Fig.~\ref{fig:all-curves} use Eq.~\eqref{eq:key-length} with these bounds. Figure~\ref{fig:all-curves} shows the curves of Fig.~1 of the main text together with those obtained with the relaxed bounds $\Gamma^+$.

{
    \subsection{Two \texorpdfstring{intensity settings}{intensity settings}}\label{sec:one-decoy}
    We use the protocol of Sec.~\ref{sec:key-two}, with intensities $\mu>\nu>0$ selected with probabilities $p_\gamma>0$.
    Let $m_{\Z,\gamma}$ be the number of bit errors with intensity $\gamma$ in $\mathcal{Z}^{\rm sift}$, with total $M_\Z=\sum_\gamma m_{\Z,\gamma}$, and let $m_{j,\Z}$ be the number of $j$-photon bit errors.
    As in Eqs.~\eqref{eq:decoy-mean} and~\eqref{eq:decoy-mean-errors}, for $\gamma\in\{\mu,\nu\}$,
    \begin{equation}\label{eq:one-mean}
        n_{\Z,\gamma}^{*}=\sum_{j\ge0}p_{\gamma|j}\,n_{j,\Z},
        \qquad
        m_{\Z,\gamma}^{*}=\sum_{j\ge0}p_{\gamma|j}\,m_{j,\Z},
    \end{equation}
    where the sum in $\tau_j$ now runs over $\mu$ and $\nu$, and the same relations hold in $\mathcal{X}^{\rm test}$.
    The confidence limits $n_{\Z,\gamma}^{\pm}$ and $m_{\Z,\gamma}^{\pm}$ are defined as in Eqs.~\eqref{eq:decoy-ci} and~\eqref{eq:decoy-ci-errors}, respectively.
    With only two intensities, a lower bound on $n_{1,\Z}$ requires an upper bound on $n_{0,\Z}$, which Refs.~\cite{rusca,wiesemann} obtain from the bit errors using the fact that each vacuum detection in $\mathcal{Z}^{\rm sift}$ or $\mathcal{X}^{\rm test}$ is a bit error with probability $1/2$ (Sec.~\ref{sec:key-proof}).

    \subsubsection{Upper bound on the vacuum counts}
    Keeping only the $j=0$ term in the error relation of Eq.~\eqref{eq:one-mean} at $\gamma=\nu$ gives $m_{0,\Z}\le m_{\Z,\nu}^{*}/p_{\nu|0}$~\cite[Eq.~(A15)]{rusca}.
    At $\gamma=\mu$, since $\mu>\nu$ implies that $p_{\mu|j}$ increases with $j$ (so $p_{\mu|j}\ge p_{\mu|0}$), this bound is at least $M_\Z$ and never improves on $m_{0,\Z}\le M_\Z$~\cite[Eq.~(A11)]{rusca}.
    Using the exact binomial tail $\mathcal{V}^{\rm ex}_\varepsilon$ of Eq.~\eqref{eq:decoy-V} for $m_{0,\Z}$ and the upper limit $m_{\Z,\nu}^{+}$, we obtain
    \begin{equation}\label{eq:one-vac}
        n_{0,\Z}\overset{2\varepsilon}{\le}n_{0,\Z}^{\mathrm U}:=\min\Big\{N_\Z,\ \mathcal{V}^{\rm ex}_\varepsilon\big(\min\{M_\Z,\lfloor m_{\Z,\nu}^{+}/p_{\nu|0}\rfloor\}\big)\Big\}.
    \end{equation}
    References~\cite[Eq.~(A16)]{rusca} and~\cite[Eq.~(110)]{wiesemann} instead apply Hoeffding's inequality to both $m_{0,\Z}$ and $m_{\Z,\nu}^{*}$. With the exact binomial tail and the exact Poisson-binomial limit~\cite[SM Eq.~(18)]{sharp}, Eq.~\eqref{eq:one-vac} is never weaker.

    \subsubsection{Lower bound on the single-photon counts}
    Taking $\mu^2$ times Eq.~\eqref{eq:one-mean} at $\nu$, scaled by $\mathrm e^{\nu}/p_\nu$, minus $\nu^2$ times it at $\mu$, scaled by $\mathrm e^{\mu}/p_\mu$, eliminates the two-photon term. Dropping the nonpositive $j\ge3$ terms gives~\cite[Eqs.~(A7)--(A10)]{rusca}
    \begin{equation}\label{eq:one-rusca}
        n_{1,\Xe}\ge\frac{\mu\tau_1}{\nu(\mu-\nu)}\left(\frac{\mathrm e^{\nu}}{p_\nu}n_{\Xe,\nu}^{*}-\frac{\nu^2}{\mu^2}\frac{\mathrm e^{\mu}}{p_\mu}n_{\Xe,\mu}^{*}-\frac{\mu^2-\nu^2}{\mu^2}\frac{n_{0,\Xe}}{\tau_0}\right).
    \end{equation}
    References~\cite[Eq.~(A17)]{rusca} and~\cite[Eq.~(115)]{wiesemann} bound $n_{\Xe,\nu}^{*}$, $n_{\Xe,\mu}^{*}$, and $n_{0,\Xe}$ separately, which requires four statistical estimates.
        Instead, using $n_{\Xe,\mu}^{*}=N_\Xe-n_{\Xe,\nu}^{*}$~\cite{xu} leaves only $n_{\Xe,\nu}^{*}$, with a positive coefficient, so with Eq.~\eqref{eq:one-vac}
    \begin{equation}\label{eq:one-key}
        n_{1,\Xe}\overset{3\varepsilon}{\ge}n_{1,\Xe}^{\mathrm L}:=\frac{\mu\tau_1}{\nu(\mu-\nu)}\left[\left(\frac{\mathrm e^{\nu}}{p_\nu}+\frac{\nu^2}{\mu^2}\frac{\mathrm e^{\mu}}{p_\mu}\right)n_{\Xe,\nu}^{-}-\frac{\nu^2}{\mu^2}\frac{\mathrm e^{\mu}}{p_\mu}N_\Xe-\frac{\mu^2-\nu^2}{\mu^2}\frac{n_{0,\Xe}^{\mathrm U}}{\tau_0}\right].
    \end{equation}
    Because Hoeffding's limits satisfy $n_{\Z,\mu}^{+}=N_\Z-n_{\Z,\nu}^{-}$, Eq.~\eqref{eq:one-key} with the exact Poisson-binomial limit~\cite[SM Eq.~(18)]{sharp} and Eq.~\eqref{eq:one-vac} is never weaker than the Hoeffding bound of Refs.~\cite[Eq.~(A17)]{rusca} and~\cite[Eq.~(115)]{wiesemann}, and needs one fewer statistical estimate.

    \subsubsection{Upper bound on the single-photon test errors}
    Since $\nu$ is the smaller intensity, $p_{\nu|j}$ decreases with $j$, so $p_{\nu|j}<p_{\nu|0}$ for all $j\ge1$.
    Bounding $p_{\nu|j}\le p_{\nu|0}$ for all $j\ne1$ in the error relation of Eq.~\eqref{eq:one-mean} in $\mathcal{X}^{\rm test}$ at $\gamma=\nu$ gives $m_{\X,\nu}^{*}\le p_{\nu|1}\,m_{1,\X}+p_{\nu|0}\,(M_\X-m_{1,\X})$.
    Solving for $m_{1,\X}$ with the lower limit $m_{\X,\nu}^{-}$ and combining with $m_{1,\X}\le M_\X$ yields
    \begin{equation}\label{eq:one-error}
        m_{1,\X}\overset{\varepsilon}{\le}m_{1,\X}^{\mathrm U}:=\bigg\lfloor\min\left\{M_\X,\ \frac{p_{\nu|0}\,M_\X-m_{\X,\nu}^{-}}{p_{\nu|0}-p_{\nu|1}}\right\}\bigg\rfloor.
    \end{equation}
    References~\cite[Eq.~(A22)]{rusca} and~\cite[Eq.~(116)]{wiesemann} instead bound $m_{\X,\mu}^{*}$ and $m_{\X,\nu}^{*}$ separately using Hoeffding's inequality, which requires two statistical estimates. Because Hoeffding's limits satisfy $m_{\X,\mu}^{+}=M_\X-m_{\X,\nu}^{-}$, Eq.~\eqref{eq:one-error} with the exact Poisson-binomial limit~\cite[SM Eq.~(18)]{sharp} is never weaker and needs one fewer statistical estimate.

    \par
        \subsubsection{Upper bound on the phase-error rate}
        The vacuum test count satisfies Eq.~\eqref{eq:decoy-e-v}, with $\mathcal{V}_\varepsilon$ rather than $\mathcal{V}^{\rm ex}_\varepsilon$ so that its increments $\mathcal{V}_\varepsilon(m+1)-\mathcal{V}_\varepsilon(m)$ are bounded.
        Since $\nu$ is the smaller intensity, $p_{\nu|j}\le p_{\nu|2}$ for all $j\ge2$, so Eq.~\eqref{eq:one-mean} in $\mathcal{X}^{\rm test}$ at $\gamma=\nu$ gives $n_{\X,\nu}^{*}\le p_{\nu|0}\,n_{0,\X}+p_{\nu|1}\,n_{1,\X}+p_{\nu|2}(N_\X-n_{0,\X}-n_{1,\X})$.
        Since $p_{\nu|0}>p_{\nu|1}>p_{\nu|2}$, the lower limit $n_{\X,\nu}^{-}$, Eq.~\eqref{eq:decoy-e-v}, and $n_{1,\X}\ge m_{1,\X}$ give
        \begin{equation}\label{eq:one-t-coupled}
            n_{1,\X}\overset{2\varepsilon}{\ge}\mathcal{N}_{1,\X}(m_{1,\X}),\qquad\mathcal{N}_{1,\X}(m):=\max\left\{m,\ \left\lceil\frac{n_{\X,\nu}^{-}-p_{\nu|2}N_\X}{p_{\nu|1}-p_{\nu|2}}-\frac{p_{\nu|0}-p_{\nu|2}}{p_{\nu|1}-p_{\nu|2}}\,\mathcal{N}_{0,\X}(m)\right\rceil\right\}.
        \end{equation}
        As in Eq.~\eqref{eq:decoy-sigma}, $\mathcal{N}_{1,\X}(m)-\mathcal{N}_{1,\X}(m-1)\le\sigma:=\lceil4(p_{\nu|0}-p_{\nu|2})/(p_{\nu|1}-p_{\nu|2})\rceil$ for every integer $1\le m\le M_\X$.
        Putting it all together, Eqs.~\eqref{eq:decoy-t-slope}--\eqref{eq:decoy-phi-coupled} and the degenerate cases after Eq.~\eqref{eq:decoy-phi-coupled} then give $e'$ and $\phi_{1,\Z}^{\mathrm U,\mathrm{joint}}$ with this $\sigma$, $\mathcal{N}_{1,\X}$ from Eq.~\eqref{eq:one-t-coupled}, $n_{1,\Z}^{\mathrm L}$ from Eq.~\eqref{eq:one-key}, and $m_{1,\X}^{\mathrm U}$ from Eq.~\eqref{eq:one-error}.
    \par

    \par
        \subsubsection{Lower bound on the entropy term}
        As in Sec.~\ref{sec:two-decoy}, the key length uses a lower bound $G^{\mathrm L}$ on $n_{0,\Z}+\beta\,n_{1,\Z}$.
            The vacuum counts satisfy~\cite[Eq.~(A19)]{rusca},~\cite[Eq.~(102)]{wiesemann}
        \begin{equation}\label{eq:one-vac-lower}
            n_{0,\Z}\ge\frac{\tau_0}{\mu-\nu}\left(\frac{\mu\,\mathrm e^{\nu}}{p_\nu}n_{\Z,\nu}^{*}-\frac{\nu\,\mathrm e^{\mu}}{p_\mu}n_{\Z,\mu}^{*}\right).
        \end{equation}
        Bounding the vacuum and single-photon terms separately, with Eq.~\eqref{eq:one-vac-lower}~\cite[Eq.~(103)]{wiesemann} and $n_{1,\Z}^{\mathrm L}$ of Eq.~\eqref{eq:one-key}, gives
        \begin{equation}\label{eq:one-G-separate}
            n_{0,\Z}+\beta\,n_{1,\Z}\overset{4\varepsilon}{\ge}\text{}\max\left\{0,\ \frac{\tau_0}{\mu-\nu}\left(\frac{\mu\,\mathrm e^{\nu}}{p_\nu}n_{\Z,\nu}^{-}-\frac{\nu\,\mathrm e^{\mu}}{p_\mu}n_{\Z,\mu}^{+}\right)\right\}{}+\beta\,n_{1,\Z}^{\mathrm L}.
        \end{equation}
        Here $n_{1,\Z}^{\mathrm L}$ takes the largest vacuum count $n_{0,\Z}^{\mathrm U}$ that the data allow, whereas the vacuum term in Eq.~\eqref{eq:one-G-separate} takes the smallest.
        A joint bound avoids this.
        Repeating the derivation of Eq.~\eqref{eq:one-key} from Eq.~\eqref{eq:one-rusca} with the actual $n_{0,\Z}$ in place of $n_{0,\Z}^{\mathrm U}$ gives
        \begin{equation}\label{eq:one-joint-pair}
            n_{1,\Z}\overset{\varepsilon}{\ge}n_{1,\Z}^{\mathrm L}+\frac{\tau_1(\mu+\nu)}{\mu\nu\tau_0}\left(n_{0,\Z}^{\mathrm U}-n_{0,\Z}\right).
        \end{equation}
        Adding $n_{0,\Z}=n_{0,\Z}^{\mathrm U}-(n_{0,\Z}^{\mathrm U}-n_{0,\Z})$ to $\beta$ times Eq.~\eqref{eq:one-joint-pair} yields
        \begin{equation}\label{eq:one-joint-lin}
            n_{0,\Z}+\beta\,n_{1,\Z}\overset{\varepsilon}{\ge}\beta\,n_{1,\Z}^{\mathrm L}+n_{0,\Z}^{\mathrm U}-\left(1-\frac{\beta\tau_1(\mu+\nu)}{\mu\nu\tau_0}\right)\left(n_{0,\Z}^{\mathrm U}-n_{0,\Z}\right).
        \end{equation}
        To bound the last term, we need both upper and lower bounds on $n_{0,\Z}$.
        Equation~\eqref{eq:one-vac} already gives $n_{0,\Z}\overset{2\varepsilon}{\le}n_{0,\Z}^{\mathrm U}$, and substituting $n_{\Z,\mu}^{*}=N_\Z-n_{\Z,\nu}^{*}$ into Eq.~\eqref{eq:one-vac-lower} gives a lower bound that reuses the limit $n_{\Z,\nu}^{-}$ of $n_{1,\Z}^{\mathrm L}$,
        \begin{equation}\label{eq:one-vac-lower-norm}
            n_{0,\Z}\overset{\varepsilon}{\ge}n_{0,\Z}^{\mathrm L}:=\frac{\tau_0}{\mu-\nu}\left[\left(\frac{\mu\,\mathrm e^{\nu}}{p_\nu}+\frac{\nu\,\mathrm e^{\mu}}{p_\mu}\right)n_{\Z,\nu}^{-}-\frac{\nu\,\mathrm e^{\mu}}{p_\mu}N_\Z\right].
        \end{equation}
        Since $0\overset{2\varepsilon}{\le}n_{0,\Z}^{\mathrm U}-n_{0,\Z}\overset{\varepsilon}{\le}n_{0,\Z}^{\mathrm U}-\max\{0,n_{0,\Z}^{\mathrm L}\}$, whose bounds are the three contributing to $n_{1,\Z}^{\mathrm L}$, minimizing the right-hand side of Eq.~\eqref{eq:one-joint-lin} over $n_{0,\Z}$ gives
        \begin{equation}\label{eq:one-G}
            n_{0,\Z}+\beta\,n_{1,\Z}\overset{3\varepsilon}{\ge}G^{\mathrm L}:=\beta\,n_{1,\Z}^{\mathrm L}+n_{0,\Z}^{\mathrm U}-\max\left\{0,\ 1-\frac{\beta\tau_1(\mu+\nu)}{\mu\nu\tau_0}\right\}\left(n_{0,\Z}^{\mathrm U}-\max\{0,n_{0,\Z}^{\mathrm L}\}\right).
        \end{equation}
    \par

    \par
        \subsubsection{Key length}
        As in Sec.~\ref{sec:two-decoy}, the simulations set $\phi_{1,\Z}^{\rm th}$ to the minimum of $\phi_{1,\Z}^{\mathrm U,\mathrm{joint}}$ and $1/2$, and $G^{\rm th}=G^{\mathrm L}$ of Eq.~\eqref{eq:one-G} at $\beta=1-h_2(\phi_{1,\Z}^{\rm th})$, and Eq.~\eqref{eq:key-length} gives the key length.
    \par

    The two-intensity analysis uses seven one-sided statistical bounds.
        Three are the limit $n_{\Z,\nu}^{-}$ and the two bounds of Eq.~\eqref{eq:one-vac}, which enter $n_{1,\Z}^{\mathrm L}$.
        Two are the limit $n_{\X,\nu}^{-}$ of Eq.~\eqref{eq:one-t-coupled} and the bound of Eq.~\eqref{eq:decoy-e-v}.
        The other two are the limit $m_{\X,\nu}^{-}$ of Eq.~\eqref{eq:one-error} and the phase-error bound of Eq.~\eqref{eq:decoy-phi-coupled}.
        The total failure probability of the decoy-state and phase-error bounds is therefore $7\varepsilon$, so $\varepsilon=\epsilon_{\rm PE}/7$.

}

\section{Channel model}\label{sec:channel}
{
    The simulations of the main text and of this Supplemental Material use the channel model of Ref.~\cite[SM~II\,D]{sharp}, which we summarize here.
    A pulse of intensity $\gamma$ produces a detection with probability
    \begin{equation}\label{eq:channel-D}
        D_\gamma:=1-(1-2p_{\rm d})\,\mathrm e^{-\eta\gamma},
    \end{equation}
    and a detection with a bit error with probability
    \begin{equation}\label{eq:channel-e}
        e_\gamma:=p_{\rm d}+e_{\rm mis}\left(1-\mathrm e^{-\eta\gamma}\right),
    \end{equation}
    where $p_{\rm d}$ is the dark-count probability of each of Bob's two detectors, $e_{\rm mis}$ is the misalignment error rate, and $\eta$ is the overall system efficiency, so that $-10\log_{10}\eta$ is the system loss in dB.
    With three intensities, the expected intensity-resolved counts are
    \begin{equation}\label{eq:channel-counts}
        \mathbb E[n_{\Z,\gamma}]=\frac{N_\Z\,p_\gamma D_\gamma}{p_\mu D_\mu+p_\nu D_\nu+p_\omega D_\omega},\qquad
        \mathbb E[m_{\X,\gamma}]=\frac{N_\X\,p_\gamma e_\gamma}{p_\mu D_\mu+p_\nu D_\nu+p_\omega D_\omega},
    \end{equation}
    and $\mathbb E[n_{\X,\gamma}]$ follows by replacing $\Z$ with $\X$. With two intensities, the $\omega$ terms are absent.
    These expected counts are the inputs to the decoy-state bounds, and the thresholds $\phi_{1,\Z}^{\rm th}$ and $G^{\rm th}$ are set to $\min\{\phi_{1,\Z}^{\mathrm U},1/2\}$ and $G^{\mathrm L}$ evaluated at them, where $\phi_{1,\Z}^{\mathrm U}$ is the phase-error bound of the corresponding analysis.
    The error-correction leakage is $\lambda_{\rm EC}=1.2\,N_\Z h_2(\theta)$, where $\theta:=\sum_\gamma p_\gamma e_\gamma/\sum_\gamma p_\gamma D_\gamma$ is the expected bit error rate of the sifted key.
}

\section{Comparison with linear programming}\label{sec:heatmap}
{
    Figures~\ref{fig:ratio-two} and~\ref{fig:ratio-one} compare the key rate of this work with that of the LP analysis of the main text for three and two intensities over a broad range of losses and dark-count probabilities.
    All parameters not varied in the figures match the values used in the main text, and for each point all key rates are optimized separately over $\mu$, $\nu$, their probabilities, and the $\Z$-basis probability $q_\Z$.
    In particular, $\epsilon_{\rm PE}=\epsilon_{\rm PA}=\epsilon_{\rm cor}=10^{-8}$, giving $\epsilon_{\rm sec}=2\times10^{-8}$ for three intensity settings and $3\times10^{-8}$ for two [Eqs.~\eqref{eq:key-secrecy} and~\eqref{eq:key-secrecy-two}].

    For both protocols, the LP analysis uses Eq.~\eqref{eq:published-bound} and minimizes $n_{0,\Z}$ and $n_{1,\Z}$ separately over the same constraints.
    At low loss, Alice sends fewer multiphoton pulses than there are detections, so bounding the multiphoton counts by an upper bound on the multiphoton pulses sent tightens the bounds of Sec.~\ref{sec:decoy}.
    At the $40$~dB channel of Fig.~1 of the main text, this bound does not tighten the decoy-state bounds and its extra statistical bounds lower the key rate, so Sec.~\ref{sec:decoy} omits it.
    Figures~\ref{fig:ratio-two} and~\ref{fig:ratio-one} include it in the analytical bounds and, for two intensities, also in the LPs.

    To derive the multiphoton bound used in both Secs.~\ref{sec:lp-two} and~\ref{sec:lp-one}, let $T_\Z$ be the number of rounds in which Alice and Bob both choose the $\Z$ basis.
    This requires Bob to choose his basis actively and to announce it in every round, including rounds without a detection.
    The photon number of each pulse is independent of the basis choices, so the number $S_\Z$ of these rounds in which Alice emits two or more photons is binomial, with $T_\Z$ trials and success probability
    \begin{equation}\label{eq:decoy-P2}
        P_{\ge2}:=\sum_\gamma p_\gamma\left[1-(1+\gamma)\mathrm e^{-\gamma}\right],
    \end{equation}
    where the sum runs over the intensities of the protocol.
    Each detection in $\mathcal{Z}^{\rm sift}$ of a pulse that Alice emitted with two or more photons occurs in one of these rounds, so $\sum_{j\ge2}n_{j,\Z}\le S_\Z$.
    We need an upper bound on $S_\Z$ that fails with probability at most $\varepsilon$, that is, an upper bound on the $(1-\varepsilon)$-quantile of $\mathrm{Bin}(T_\Z,P_{\ge2})$. We obtain it by inverting a lower confidence bound on the mean $T_\Z P_{\ge2}$.
    With $B^-$ being the exact or relaxed confidence bound of Ref.~\cite[SM Eqs.~(18) and (13)]{sharp}, let
    \begin{equation}\label{eq:decoy-C}
        \mathcal{C}_\Z:=\max\left\{c:B^{-}(\varepsilon,c,T_\Z)\le T_\Z P_{\ge2}\right\}.
    \end{equation}
    Since $B^-$ is nondecreasing in its second argument, $S_\Z>\mathcal{C}_\Z$ implies $B^-(\varepsilon,S_\Z,T_\Z)>T_\Z P_{\ge2}$, which occurs with probability at most $\varepsilon$.
    Hence
    \begin{equation}\label{eq:decoy-cap}
        \sum_{j\ge2}n_{j,\Z}\overset{\varepsilon}{\le}\mathcal{C}_\Z,
        \qquad\text{so}\qquad
        n_{0,\Z}+n_{1,\Z}\overset{\varepsilon}{\ge}N_\Z-\mathcal{C}_\Z.
    \end{equation}
    The same holds in $\mathcal{X}^{\rm test}$, with $\mathcal{C}_\X$ defined by Eq.~\eqref{eq:decoy-C} with the number $T_\X$ of rounds in which Alice and Bob both choose the $\X$ basis.
    The multiphoton bound enters the decoy-state analysis in three places: the single-photon key counts, the entropy term, and the single-photon test counts.
}

\subsection{Three \texorpdfstring{intensity settings}{intensity settings}}\label{sec:lp-two}
For the single-photon key counts, bounding $p_{\nu|j}\le1$ for $j\ge2$ in Eq.~\eqref{eq:decoy-mean} at $\gamma=\nu$ and substituting $n_{0,\Z}=N_\Z-n_{1,\Z}-\sum_{j\ge2}n_{j,\Z}$ gives
\begin{equation}\label{eq:lp-nu-row}
    n_{\Z,\nu}^{*}\le p_{\nu|0}N_\Z+(p_{\nu|1}-p_{\nu|0})\,n_{1,\Z}+(1-p_{\nu|0})\sum_{j\ge2}n_{j,\Z}.
\end{equation}
For $p_{\nu|1}>p_{\nu|0}$, the lower limit $n_{\Z,\nu}^{-}$ of Eq.~\eqref{eq:decoy-ci} and Eq.~\eqref{eq:decoy-cap} then give a second lower bound on $n_{1,\Z}$.
Its limit $n_{\Z,\nu}^{-}$ also enters $n_{1,\Z}^{\mathrm L}$ of Eq.~\eqref{eq:decoy-key}, so
\begin{equation}\label{eq:decoy-key-ext}
    n_{1,\Z}\overset{3\varepsilon}{\ge}n_{1,\Z}^{\mathrm L'}:=\max\left\{n_{1,\Z}^{\mathrm L},\ \frac{n_{\Z,\nu}^{-}-p_{\nu|0}N_\Z-(1-p_{\nu|0})\,\mathcal{C}_\Z}{p_{\nu|1}-p_{\nu|0}}\right\},
\end{equation}
where the second entry is dropped if $p_{\nu|1}\le p_{\nu|0}$.

For the entropy term, $\beta\le1$ and Eq.~\eqref{eq:decoy-cap} give
\begin{equation}\label{eq:decoy-G-cap}
    n_{0,\Z}+\beta\,n_{1,\Z}\ge\beta\,(n_{0,\Z}+n_{1,\Z})\overset{\varepsilon}{\ge}\beta\,(N_\Z-\mathcal{C}_\Z).
\end{equation}
When $a_\omega\ge a_\mu$, Eq.~\eqref{eq:decoy-mean} at $\gamma=\omega$ yields an additional lower bound on the entropy term at no extra failure-probability cost, without using $\mathcal{C}_\Z$.
As in Eq.~\eqref{eq:one-joint-pair}, repeating the derivation of Eq.~\eqref{eq:decoy-key} with the mean $n_{\Z,\omega}^{*}$ in place of $n_{\Z,\omega}^{+}$ gives
\begin{equation}\label{eq:lp-k-mean}
    n_{1,\Z}\overset{\varepsilon}{\ge}n_{1,\Z}^{\mathrm L}+(a_\omega-a_\mu)\big(n_{\Z,\omega}^{+}-n_{\Z,\omega}^{*}\big).
\end{equation}
Since $p_{\omega|j}\le p_{\omega|1}$ for $j\ge1$, Eq.~\eqref{eq:decoy-mean} at $\gamma=\omega$ gives $n_{\Z,\omega}^{*}\le p_{\omega|0}\,n_{0,\Z}+p_{\omega|1}(N_\Z-n_{0,\Z})$, so
\begin{equation}\label{eq:lp-n0-omega}
    n_{0,\Z}\ge\max\left\{0,\ \frac{n_{\Z,\omega}^{*}-p_{\omega|1}N_\Z}{p_{\omega|0}-p_{\omega|1}}\right\}.
\end{equation}
The sum of Eq.~\eqref{eq:lp-n0-omega} and $\beta$ times Eq.~\eqref{eq:lp-k-mean} is piecewise linear in $n_{\Z,\omega}^{*}$, which satisfies $n_{\Z,\omega}^{*}\overset{\varepsilon}{\le}n_{\Z,\omega}^{+}$, and smallest at $n_{\Z,\omega}^{*}=\min\{p_{\omega|1}N_\Z,\,n_{\Z,\omega}^{+}\}$ or $n_{\Z,\omega}^{*}=n_{\Z,\omega}^{+}$, which gives
\begin{equation}\label{eq:decoy-G-omega}
    n_{0,\Z}+\beta\,n_{1,\Z}\overset{2\varepsilon}{\ge}G^{\mathrm L}_\omega:=\beta\,n_{1,\Z}^{\mathrm L}+\min\left\{\frac{1}{p_{\omega|0}-p_{\omega|1}},\ \beta(a_\omega-a_\mu)\right\}\max\left\{0,\ n_{\Z,\omega}^{+}-p_{\omega|1}N_\Z\right\}.
\end{equation}
Its two bounds are those of $n_{1,\Z}^{\mathrm L}$.
Because it uses $n_{\Z,\omega}^{+}$ rather than $n_{\Z,\omega}^{-}$, $G^{\mathrm L}_\omega$ improves on Eq.~\eqref{eq:decoy-G} at low dark counts (where $n_{\Z,\omega}^{-}=0$ while $n_{\Z,\omega}^{+}>p_{\omega|1}N_\Z$), whereas its effect at the channel of Fig.~1 of the main text is negligible.

For the test counts, substituting the vacuum bound $n_{0,\X}\overset{\varepsilon}{\le}\mathcal{N}_{0,\X}(m_{1,\X})$ of Eq.~\eqref{eq:decoy-e-v} and the multiphoton bound $\sum_{j\ge2}n_{j,\X}\overset{\varepsilon}{\le}\mathcal{C}_\X$ of Eq.~\eqref{eq:decoy-cap} into $n_{1,\X}=N_\X-n_{0,\X}-\sum_{j\ge2}n_{j,\X}$ gives
\begin{equation}\label{eq:decoy-t-cap}
    n_{1,\X}\overset{2\varepsilon}{\ge}\big\lceil N_\X-\mathcal{N}_{0,\X}(m_{1,\X})-\mathcal{C}_\X\big\rceil.
\end{equation}
Like $\mathcal{N}_{1,\X}$ of Eq.~\eqref{eq:decoy-t-coupled}, the right side is nondecreasing in $m_{1,\X}$, and its increments are at most $4\le\sigma$.
Equations~\eqref{eq:decoy-sigma}--\eqref{eq:decoy-phi-coupled} therefore hold with
\begin{equation}\label{eq:decoy-N1-cap}
    \mathcal{N}'_{1,\X}(m):=\max\left\{\mathcal{N}_{1,\X}(m),\ \big\lceil N_\X-\mathcal{N}_{0,\X}(m)-\mathcal{C}_\X\big\rceil\right\}
\end{equation}
in place of $\mathcal{N}_{1,\X}(m)$.

\begin{figure}[t]
    \centering
    \includegraphics[width=0.75\columnwidth]{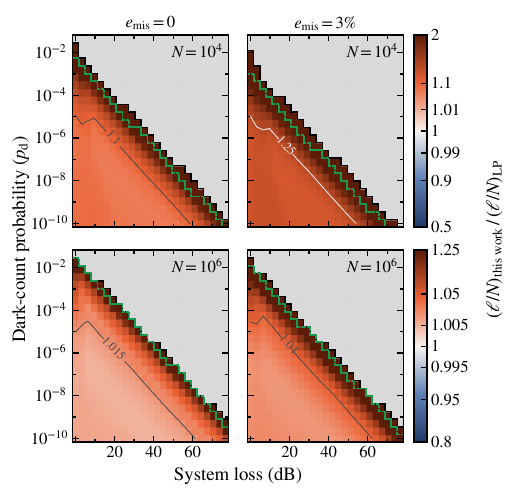}
    \caption{Ratio of the exact key rate of this work to that of the LP of the main text for three intensities, versus system loss and dark-count probability $p_{\rm d}$, for $e_{\rm mis}=0$ and $3\%$ and $N=10^4$ and $10^6$.
            Gray cells have no key in either analysis.
            Black solid and green dotted lines mark the edges of the positive-key regions of this work and of the LP, overlapping where they coincide.
            Each row has its own color scale, with red cells where the key rate of this work exceeds that of the LP and blue cells where it falls below.
            Thin lines are contours of the ratio, labeled by its value.
            This work uses the bounds of Sec.~\ref{sec:lp-two}, whose total failure probability is $10\varepsilon$, with $\varepsilon=\epsilon_{\rm PE}/10$. The LP uses $\varepsilon=\epsilon_{\rm PE}/21$.
            All rates use the key length of Eq.~\eqref{eq:key-length} with $\epsilon_{\rm PE}=\epsilon_{\rm PA}=\epsilon_{\rm cor}=10^{-8}$.}
    \label{fig:ratio-two}
\end{figure}

For Fig.~\ref{fig:ratio-two}, $\lceil n_{1,\Z}^{\mathrm L'}\rceil$ and $\mathcal{N}'_{1,\X}$ replace $\lceil n_{1,\Z}^{\mathrm L}\rceil$ and $\mathcal{N}_{1,\X}$ in Eq.~\eqref{eq:decoy-phi-coupled}, and $G^{\rm th}$ in Eq.~\eqref{eq:key-length} is set to the largest of $G^{\mathrm L}$, $\beta(N_\Z-\mathcal{C}_\Z)$, and, for $a_\omega\ge a_\mu$, $G^{\mathrm L}_\omega$.
The bounds $\mathcal{C}_\Z$ and $\mathcal{C}_\X$ raise the total failure probability of the decoy-state and phase-error bounds from $8\varepsilon$ to $10\varepsilon$.

In Fig.~\ref{fig:ratio-two}, our analytical bounds achieve higher key rates than the LP at every sampled point where both yield a positive key and give a wider positive-key region.

\subsection{Two \texorpdfstring{intensity settings}{intensity settings}}\label{sec:lp-one}
\begin{figure}[t]
    \centering
    \includegraphics[width=0.75\columnwidth]{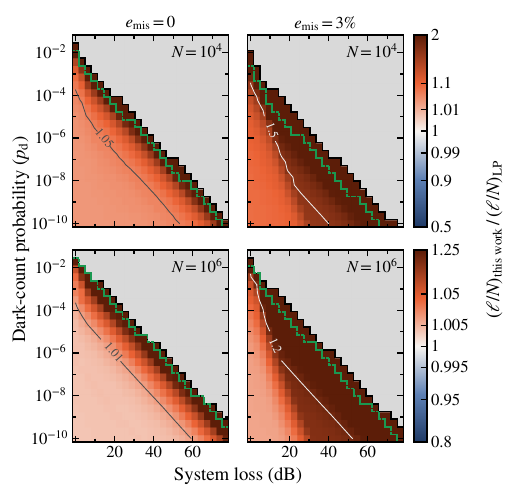}
    \caption{As in Fig.~\ref{fig:ratio-two}, for two intensities, with the bounds of Sec.~\ref{sec:lp-one}, whose total failure probability is $10\varepsilon$, $\varepsilon=\epsilon_{\rm PE}/10$ (and $\epsilon_{\rm PE}/14$ for the LP), and $\epsilon_{\rm sec}=3\times10^{-8}$.}
    \label{fig:ratio-one}
\end{figure}

With two intensities, a lower bound on $n_{1,\Z}$ follows directly from the upper bounds on the vacuum and multiphoton counts.
Since $n_{1,\Z}=N_\Z-n_{0,\Z}-\sum_{j\ge2}n_{j,\Z}$, Eqs.~\eqref{eq:one-vac} and~\eqref{eq:decoy-cap} give $n_{1,\Z}\overset{3\varepsilon}{\ge}N_\Z-n_{0,\Z}^{\mathrm U}-\mathcal{C}_\Z$.
The two bounds of $n_{0,\Z}^{\mathrm U}$ also enter $n_{1,\Z}^{\mathrm L}$ of Eq.~\eqref{eq:one-key}, so
\begin{equation}\label{eq:one-key-ext}
    n_{1,\Z}\overset{4\varepsilon}{\ge}n_{1,\Z}^{\mathrm L'}:=\max\left\{n_{1,\Z}^{\mathrm L},\ N_\Z-n_{0,\Z}^{\mathrm U}-\mathcal{C}_\Z\right\}.
\end{equation}
Equations~\eqref{eq:decoy-G-cap} and~\eqref{eq:decoy-t-cap}--\eqref{eq:decoy-N1-cap} hold as in Sec.~\ref{sec:lp-two}, with $\mathcal{N}_{1,\X}$ of Eq.~\eqref{eq:one-t-coupled} and $\sigma\ge4$ of Sec.~\ref{sec:one-decoy}.
For the test counts, keeping only the $j=0,1$ terms of the $\mathcal{X}^{\rm test}$ version of Eq.~\eqref{eq:one-mean} at $\gamma=\nu$ and substituting $n_{0,\X}=N_\X-n_{1,\X}-\sum_{j\ge2}n_{j,\X}$ gives a further bound, which extends Eq.~\eqref{eq:decoy-N1-cap} to
\begin{equation}\label{eq:one-N1-cap}
    \mathcal{N}'_{1,\X}(m):=\max\left\{\mathcal{N}_{1,\X}(m),\ \left\lceil N_\X-\mathcal{N}_{0,\X}(m)-\mathcal{C}_\X\right\rceil,\ \left\lceil\frac{p_{\nu|0}(N_\X-\mathcal{C}_\X)-n_{\X,\nu}^{+}}{p_{\nu|0}-p_{\nu|1}}\right\rceil\right\}.
\end{equation}
For Fig.~\ref{fig:ratio-one}, $\lceil n_{1,\Z}^{\mathrm L'}\rceil$ and $\mathcal{N}'_{1,\X}$ replace $\lceil n_{1,\Z}^{\mathrm L}\rceil$ and $\mathcal{N}_{1,\X}$ in Eq.~\eqref{eq:decoy-phi-coupled}, and $G^{\rm th}$ in Eq.~\eqref{eq:key-length} is set to $\max\{G^{\mathrm L},\,\beta(N_\Z-\mathcal{C}_\Z)\}$.
The bounds $\mathcal{C}_\Z$, $\mathcal{C}_\X$, and $n_{\X,\nu}^{+}$ raise the total failure probability of the decoy-state and phase-error bounds from $7\varepsilon$ to $10\varepsilon$.

The LPs use the same data as above, including the bit errors in $\mathcal{Z}^{\rm sift}$ for each intensity.
With two intensity settings, we add the upper bound of Eq.~\eqref{eq:one-vac} on $n_{0,\Z}$ and its $\mathcal{X}^{\rm test}$ counterpart.
We also include $\mathcal{C}_\Z$ and $\mathcal{C}_\X$, for a total of 14 statistical bounds.
In Fig.~\ref{fig:ratio-one}, our analytical bounds also achieve higher key rates than the LP at every sampled point where both yield a positive key and give a wider positive-key region.

